# A Bounded Neural Receiver with Exact Classical Fallback for 6G cmWave: Fair-Baseline Evaluation

**Ayman Elnashar[1,2], *Mohammed AlHaj*[1,2]**

[1]Technology Department, etisalat UAE, Dubai, UAE

[2]College of Computing and Mathematical Sciences, Khalifa University, Abu Dhabi, UAE

CORRESPONDING AUTHOR: Ayman Elnashar (e-mail*: ayman.elnashar@ku.ac.ae)*

**ABSTRACT** A learned physical-layer receiver can outperform a classical receiver, but an unconstrained neural receiver carries an operational risk: it can fail silently under conditions outside its training support, with no guarantee of falling back to the standardized baseline. This paper asks where a neural receiver actually helps at 7.125 GHz centimeter-wave (cmWave), and proposes a bounded-deviation receiver that makes the gain auditable and exactly reversible in an operator network. We evaluate it on a shared-channel link with New Radio (NR) numerology and frame structure on NVIDIA Sionna under phase noise per 3GPP TR 38.803 and in-phase/quadrature (IQ) imbalance, against a fair classical baseline that is given the IQ-imbalance compensation it is entitled to. Against this deployed classical baseline with least-squares (LS) channel estimation, the neural gain is modest and regime-dependent: about 1.44 dB at 256-ary quadrature amplitude modulation (256-QAM) in the single-input multiple-output (SIMO) configuration, where classical LS estimation and Gray demapping leave headroom, and none at rank-2, where demodulation-reference-signal (DMRS)-estimated classical compensation costs 0.21 dB relative to an oracle bound and already captures the impairment structure; against a classical chain with a pilot-fitted covariance prior the in-distribution ordering is reversed, so every gain stated is relative to the LS chain. The proposed receiver clips the neural correction to a provable per-bit envelope around the classical log-likelihood ratios (LLRs) and recovers the classical baseline exactly when the bound is set to zero (Theorem 1), so any deviation from the standardized receiver is provably reversible. A sweep of the bound traces a concave gain-versus-safety frontier; a two-axis out-of-distribution study shows the bound is benign under channel shift and protective under impairment shift, where the unconstrained receiver regresses catastrophically while the bounded receiver holds and can outperform both. With deployment-grade optimization the neural path's graphics-processing-unit (GPU) compute meets the 0.5 ms slot budget for the evaluated allocation on workstation-class accelerator hardware; full-carrier and endpoint inference remain open.

## I. Introduction

### *A. Motivation*

This paper develops a bounded-deviation neural receiver for the sixth-generation (6G) centimeter-wave (cmWave) air interface. Its motivation is not average-case gain but robustness to unanticipated drift: a receiver that meets its target under nominal conditions can fail outright when an impairment departs from the training distribution – in our measurements, an in-phase/quadrature (IQ) imbalance shift to 20 dB image-rejection ratio (IRR) leaves the unconstrained neural receiver unable to reach the 10% block-error rate (BLER) target at any swept signal-to-noise ratio (SNR) – and in an operator network the standardized receiver must then remain recoverable as a configuration state, without retraining or manual intervention. The bounded-deviation construction acts on the bit log-likelihood ratios (LLRs) that any neural receiver produces; it is therefore independent of link direction and applies to the downlink and the uplink alike, and the evaluation in this paper uses a downlink shared-channel link as a concrete testbed. In the spirit of the receiver-design discipline of prior cellular generations [1]–[3], the standardized classical receiver remains the reference point in the learned physical-layer (PHY) setting adopted here. The scope is the receive chain, from the per-chain received grid to the decoded bits, with combining across the receive chains performed inside each receiver (Section II-F). There we ask, and measure, where the assumptions of the classical receiver leave headroom for a bounded learned correction, under the deployability an operator requires: a standardized fallback and an auditable bound on the deviation from it. The primary configuration is single-input multiple-output (SIMO) 1×2; the secondary rank-2 configuration uses an explicitly labeled singular-value decomposition (SVD)-precoding surrogate (Section II-F).

The upper mid-band spectrum between 7 and 24 GHz, the cmWave band, has emerged as a strategic capacity layer for 6G wireless networks [4]–[8]. Large-array deployments at 7 GHz are expected to offset the additional propagation loss relative to C-band through array gain [7], [9], and a coverage-and-capacity evaluation of 6G at 7 GHz against fifth-generation (5G) New Radio (NR) at 3.5 GHz [9] documents two consequences that shape the physical-layer design problem: horizontal beamwidths narrowing to about three degrees, and a user equipment (UE) noise figure of 8 dB against 7 dB at C-band. Both shrink the link margin of the receive chain and make every decibel of receiver gain operationally valuable.

Four lines of prior work bear on this problem. The first is learned reception itself: end-to-end learned physical layers [10], [11] and fully-convolutional receivers such as DeepRx [12] deliver consistent link-level gains over classical processing – DeepRx outperforms an NR-compliant classical chain across the modulation-and-coding schemes it evaluated and operates across the demodulation-reference-signal (DMRS) configurations of the standard, including sparse ones – but they optimize average performance and provide neither a worst-case guarantee relative to the classical receiver nor a mechanism for exact reversion to it. The second addresses the reliability of learned models directly: predictive uncertainty, which is known to degrade under the very distribution shift it is meant to flag [13]; confidence calibration [14]; and selective prediction with a reject option [15]. Applied to a receiver, these yield soft mitigation – down-weighting or abstention – but no per-bit worst-case bound and no exact, bit-for-bit reversion to the classical receiver. The third adapts the receiver itself: mixture-of-experts routing across channel conditions, continual learning during detection, foundation-model and environment-tracking universal receivers, and post-hoc out-of-distribution detectors [16]–[20]. These are training-time or detection-time adaptations; they change what the receiver is rather than bound its worst case at inference. Conformal calibration [21] offers a different kind of formal reliability for black-box wireless artificial intelligence (AI), set-level coverage guarantees on decisions rather than a per-output deviation bound; robustness strategies for deep-learning physical layers are surveyed in [22]; and formal verification of learned physical-layer components has been demonstrated for power control [23], with no receiver-level result that we are aware of. The fourth line combines classical and neural decision statistics directly, by convex combination, gating, or confidence weighting. We evaluate this family head-to-head in Section VII. Fusion attains lower BLER under nominal conditions, and a fixed fusion setting that stays below the classical baseline on all five measured conditions does exist (Section VII-E, three seeds); but that is an observation over those conditions, not a property of the rule: for any nonzero neural contribution, none of these rules caps the per-bit deviation from the classical receiver in advance, and only the zero-contribution endpoint, which every rule shares, reverts to it exactly. The closest LLR-level work augments a classical multiple-input multiple-output (MIMO) orthogonal-frequency-division-multiplexing (OFDM) receiver with a modular, learned refinement of its LLRs [24]; unlike the projection studied here, that refinement is not constrained relative to the primary detector's output. The bounded projection studied here is complementary to all four lines: it is architecture-agnostic, applies at inference time, and provides the one property they lack – a per-bit deviation cap at every nonzero setting, with the classical receiver as an exact endpoint. The surrounding tooling has matured in parallel: trainable communication systems [11], end-to-end learned physical layers [10], [25], and model-based deep learning for wireless [26] have pushed the boundary further; NVIDIA Sionna [27] has made the reproduction of such results on 3rd Generation Partnership Project (3GPP)-compliant simulators a matter of engineering rather than research; and the 3GPP Technical Report (TR) 38.843 Study Item on AI and machine learning (ML) for the NR air interface [28] has established the standardization track on which this work builds.

### *B. Why Classical Near-Optimality at the Combiner Does Not Extend to the Receive Chain*

Prior work on worst-case linearly-constrained-minimum-variance (LCMV) beamforming for massive MIMO arrays [3] established that the classical eigenstructure-based worst-case rule is near-optimal at the spatial-combining stage of an extremely large aperture array (ELAA) [6] in signal-to-interference-plus-noise ratio (SINR): the beamforming objective has a convex signal subspace, a well-conditioned constraint grid, and a noise-plus-interference covariance that the classical robust rule exploits optimally under worst-case parameter bounds. We take that result as leaving no structural headroom for a bounded learned correction at the combiner; that inference is ours, not a measurement reported in [3].

The receive chain, which here operates on the per-chain received grid and combines across chains inside each receiver (Section II-F), is different on two counts that this paper measures, and a third that it leaves open. First, practical channel estimation leaves real headroom: the least-squares (LS) estimator of the baseline chain pays a measurable penalty against perfect channel knowledge on clustered-delay-line (CDL) channels, and joint estimation–equalization–demapping can recover part of it [29]–[34]. Second, the Gray LLR demapper assumes an additive-white-Gaussian-noise (AWGN)-equivalent post-equalization channel [35] that is violated under the radio-frequency (RF) impairments of Section II-E [36]; the dominant violation at 256-QAM (quadrature amplitude modulation) is the IQ-imbalance conjugate-image term, which produces non-Gaussian equalizer residuals; phase noise itself is largely absorbed by the DMRS-based LS channel estimate, as the attribution of Section VII-B indicates. Third, the DMRS pilot density specified in 3GPP Technical Specification (TS) 38.211 [37] is provisioned for worst-case mobility and may exceed what realized channel coherence requires; recovering this overhead with a learned estimator is a known opportunity [12] that is not pursued in this paper.

Whether these gaps translate into headroom for a bounded neural correction is, however, an empirical question, and Section VII shows the answer is regime-dependent: the headroom is real in the SIMO configuration but absent at rank-2 spatial multiplexing once the classical chain is given its IQ-imbalance compensation. The central architectural claim of this paper is therefore conditional: classical processing where it is near-optimal – at the spatial-combining stage of an array receiver, which this paper does not evaluate, and in rank-2 detection with per-chain compensation in the evaluated configuration – plus a bounded-deviation neural correction exactly where measured headroom exists, with an exact fallback to the classical baseline (Theorem 1) everywhere else.

## *C. Contributions*

The contributions of this paper are the following.

*1) Fair-baseline evaluation of the neural-receiver gain.* The neural gain is measured against a classical baseline that is given the IQ-imbalance compensation it is entitled to: a per-receive-chain, DMRS-estimated mirror-pair inverse. We show that this classical compensation alone clears the 256-QAM error floor that an uncompensated classical receiver cannot, so the residual neural advantage is assessed against a properly-equipped baseline rather than a handicapped one.

*2) Regime-dependent characterization of where the gain exists.* Over the deployed LS-estimation classical baseline, the gain is about 1.44 dB in the SIMO configuration, where classical least-squares estimation and Gray demapping leave headroom, and is absent under rank-2 spatial multiplexing, where a per-chain classical IQ-imbalance inverse is already near-optimal in the evaluated configuration. The absence of a rank-2 gain is a validated negative result for the evaluated architecture and configuration, and is reported as such. Against a classical chain with a practical pilot-fitted linear minimum mean-square error (LMMSE) prior the in-distribution ordering is reversed (17.07 against 19.05 dB), and it stays reversed when the neural receiver is retrained on that estimate (18.81 dB) (Section VII-F); every gain stated in this paper is relative to the LS chain.

*3) A bounded neural receiver with exact classical fallback.* R5 projects the neural receiver's LLRs onto a bounded-deviation envelope around the classical receiver's LLRs (Theorem 1), reverting to the classical receiver exactly at $\Delta_{\max} = 0$. The guarantee is a per-bit LLR-deviation certificate, not an end-to-end BLER guarantee; BLER behavior is measured. Compared against generic classical–neural fusion rules on identical LLR streams, a convex combination of the two receivers attains lower BLER than the bound on every condition of the fusion comparison, by 0.93 dB at the best fixed mixing weight under nominal conditions (paired comparison on shared realizations, three seeds). What the bound contributes is of a different kind. Any fixed mixing weight is an observation over the conditions tested, and the ordering among weights is condition-dependent: the nominally-optimal weight becomes 0.35 dB worse than the classical baseline at 20 dB IRR (three-seed mean, cross-seed standard deviation 0.03 dB), a condition at which the unconstrained receiver fails to reach the 10% BLER target at any swept SNR on all three seeds. The deviation bound instead holds by construction on every condition, including conditions never evaluated, and, unlike any mixture weight except zero, reverts to the classical receiver exactly. A controlled stress test with a deliberately degraded front end (Section IV-B) probes the mechanism's limits; it is a demonstration, not the motivating scenario.

*4) cmWave link-level evaluation with NR numerology and frame structure.* All receivers are evaluated on NVIDIA Sionna on a physical downlink shared channel (PDSCH) link with NR numerology and frame structure, DMRS symbol positions per TS 38.211 on a full-symbol pilot grid (Section II-B), 3GPP low-density parity-check (LDPC) coding, and CDL-C/D/E channel models applied in the frequency domain (Section II-D) at 7.125 GHz, under phase noise per 3GPP TR 38.803 and IQ-imbalance impairments. We show that the dominant impairment at 256-QAM is IQ imbalance, not phase noise. Measured results use common random numbers across the receivers of a sweep; every headline BLER quantity in the two-axis and matched-pair tables of Section VII-C and in the fusion comparison of Section VII-E is a three-seed measurement (seeds 42–44, two Monte-Carlo runs of 960 transmission time intervals (TTIs, each a 0.5 ms slot) per SNR point per seed); single-seed diagnostics are labeled as such where they appear (the rank-2 neural training ladder, the finer clip-statistics breakdowns of Section VII-C, and the $\Delta_{\max}$ ladder of the stress test in Section IV-B). Tables quote per-condition means with the cross-seed standard deviation. Common random numbers reduce the variance of the differences being compared, so the SNR gaps between receivers are more tightly resolved than the absolute BLER points alone would suggest. Differences at or below roughly 0.1 dB, such as the SIMO gap between DMRS-estimated and genie IQ-imbalance compensation (L2-real versus L2-genie, Section III-E) and the rank-2 input-transformation gaps, are within the Monte-Carlo resolution of these run lengths and are reported as indistinguishable rather than as resolved gains.

*5) Two-axis out-of-distribution* (OOD) *evaluation and the silent-failure deployment risk.* Out-of-distribution behavior is reported along two axes together. A further condition combines both shifts. Under channel shift (CDL-D, CDL-E) the unconstrained neural receiver does not regress; under impairment shift (a change in IQ-imbalance level away from training) it regresses catastrophically, while the bounded receiver holds and can outperform both the classical baseline and the unconstrained network. We position the bounded receiver as a structural answer to the silent-failure deployment risk that has kept learned receivers out of standardized radios: the exact fallback exists by construction, while its timely invocation under an unexpected failure, which requires a detection policy that this paper does not implement, is not demonstrated (Section VIII-C). We place the receiver within the 3GPP TR 38.843 [28] AI/ML lifecycle of model monitoring, rollback, and on-device deployment.

## *D. Paper Organization*

The remainder of the paper is organized as follows. Section II develops the system model (Fig. 1), including the NR shared-channel frame structure, the CDL channel models, and the RF impairments. Section III specifies the classical baseline chain and the L1/L2 IQ-imbalance compensation ladder that defines the fair baseline. Section IV presents the unconstrained neural receiver R3 and the bounded-deviation receiver R5 with Theorem 1. Section V details the training methodology and the two-axis distribution-shift protocol; Section VI gives the complexity accounting and the measured inference-latency result; Section VII reports the measured results, including measured comparisons with generic fusion baselines and clip-saturation diagnostics; Section VIII develops the operator and standardization perspective; and Section IX concludes.

## II. System Model

### *A. NR Shared-Channel Frame Structure at cmWave*

The carrier frequency is $f_{\mathrm{c}} = 7.125\ \mathrm{GHz}$, placing the system at the lower edge of the 7–24 GHz upper mid-band, often referred to as frequency range 3 (FR3) [7], [38]–[40]. The link-level evaluation uses subcarrier spacing (SCS) $\Delta f = 30$ kHz (numerology $\mu = 1$) over an allocation of 51 physical resource blocks (PRBs), that is 612 subcarriers, at the carrier above. Each PRB contains twelve subcarriers and one slot contains fourteen OFDM symbols; the nominal NR slot duration is 0.5 ms; with no cyclic prefix the simulated slot spans $14/\Delta f \approx 0.467$ ms. The channel is applied in the frequency domain without a cyclic prefix, as stated in Section II-D. PDSCH is mapping-type A with single-symbol front-loaded DMRS. The evaluated modulation and coding scheme (MCS) is index 27 of 3GPP TS 38.214 Table 5.1.3.1-2 [41]: 256-QAM with code rate $948/1024 \approx 0.93$, the stress case for receiver impairments; lower-order configurations are not evaluated beyond the simulator bring-up checks of Section VII-A. Channel coding is via the 3GPP LDPC codes of TS 38.212 [42], with the LDPC base graph selected from the code-block size and code rate per TS 38.212 [42] (base graph 1 at this operating point), the transport-block size following TS 38.214 [41].

### *B. DMRS Pilot Structure*

DMRS symbol positions follow 3GPP TS 38.211 [37], determined by the additional-DMRS parameter $N_{\mathrm{add}} \in \{0, 1, 2, 3\}$ per TS 38.211 Table 7.4.1.1.2-3 with $l_0 = 2$ (dmrs-TypeA-Position pos2) over the 14-symbol allocation: symbols {2}, {2, 11}, {2, 7, 11}, {2, 5, 8, 11}. The DMRS overhead fraction is

$$\eta_{\mathrm{DMRS}} = \frac{N_{\mathrm{add}} + 1}{14} \tag{1}$$

which evaluates to 7.1%, 14.3%, 21.4% and 28.6% at $N_{\mathrm{add}} = 0, 1, 2 \text{ and } 3$ respectively under the primary SIMO configuration: single-port single-layer transmission with pilots on all 12 subcarriers of every PRB in each DMRS-bearing OFDM symbol, so that those symbols carry no data, with the pilot values drawn as random quadrature phase-shift keying (QPSK) points rather than as the TS 38.211 sequence (the rank-2 configuration uses the same two DMRS symbols, frequency-multiplexed between its two layers). This full-symbol grid has the same data overhead as type-1 DMRS with both code-division-multiplexing (CDM) groups reserved, but it is not the standard allocation: a single-port type-1 configuration places DMRS on 6 of the 12 subcarriers of each PRB (comb-2, TS 38.211 Table 7.4.1.1.2-1 [37]) and leaves the 6 subcarriers of the other reserved CDM group empty, so the simulated grid provides twice the pilot observations per PRB of a comb-2 allocation. The denser grid strengthens the LS estimator (same pilots, linear interpolation) that both receivers use, the classical baseline on the IQ-imbalance-compensated grid and the neural receiver on the raw received grid; the neural receiver additionally consumes the pilot mask and the received grid itself (Section IV-A), so the two receivers need not benefit from the denser pilots equally. The relative neural gain under a comb-2 grid was not measured in this study, and the reported gains are therefore specific to the full-symbol grid; the configuration is listed as a limitation in Section VIII-F, and the literature reports larger neural gains when fewer DMRS symbols per slot are available [12]; the sensitivity to pilot density within a DMRS symbol, which is where the simulated grid departs from the standard, is not reported there. For other configurations (type 2, multi-layer, additional CDM groups), the per-symbol resource-element (RE) occupancy and the resulting overhead are different and must be recomputed. In the primary evaluation $N_{\mathrm{add}} = 1$ is used.

### *C. Antenna Configuration*

The gNodeB (gNB) is equipped with an ELAA uniform planar array (UPA) of $N_{\mathrm{TX}} = 256$ transmit elements arranged as a $16 \times 8$ grid of dual-polarized elements with half-wavelength inter-element spacing. This full array, together with the steering-vector geometry described next, is used only by the secondary rank-2 configuration; the primary SIMO 1×2 configuration uses a single transmit port with no transmit beamforming. The UPA aperture at 7.125 GHz is approximately $34\ \mathrm{cm} \times 17\ \mathrm{cm}$. The array manifold $\boldsymbol{a}(\theta, \varphi) \in \mathbb{C}^{256}$ factors as the Kronecker product of a 16-element azimuth and an 8-element elevation steering vector with the two-port polarization response.

The UE is equipped with two receive chains, modeled as one dual-polarized element pair. The primary configuration of this paper is therefore SIMO 1×2: a single transmit stream received on the two UE chains. The secondary rank-2 configuration transmits two spatial streams from the 256-element gNB array toward the same two UE chains. Phase noise and IQ imbalance are applied per UE receive chain as specified in Section II-E.

### *D. Channel Models*

The propagation channel between gNB and UE is modeled using the 3GPP clustered-delay-line family specified in TR 38.901 [43], whose geometry-based stochastic lineage traces to the WINNER II models [44]. Three models are used:

*CDL-C* represents a non-line-of-sight (NLOS) multi-cluster channel with twenty-four clusters and per-cluster angular spreads realized by the fixed ray offsets of TR 38.901 [43]. It is used as the training distribution for the neural receivers because it is the richest-multipath (NLOS, 24-cluster) profile of the three.

*CDL-D* represents a near-line-of-sight channel with a dominant line-of-sight (LOS) component and Ricean K-factor of 13.3 dB (as tabulated in TR 38.901, the LOS ray relative to the zero-delay cluster). It is used as the primary out-of-distribution test channel.

*CDL-E* represents a strong-LOS sparse channel with K-factor 22 dB (as tabulated in TR 38.901, the LOS ray relative to the zero-delay cluster). It is used as the secondary out-of-distribution test channel.

For each model the CDL profile is scaled to a target root-mean-square (RMS) delay spread of 100 ns following the delay-scaling procedure of TR 38.901 [43, Section 7.7.3]; the stability check of Section V-B uses 300 ns. The UE speed is 3 km/h in all reported results, with one additional DMRS position ($N_{\mathrm{add}} = 1$); at 7.125 GHz a speed of 120 km/h would correspond to a Doppler spread $f_{\mathrm{d}} = \frac{v \cdot f_{\mathrm{c}}}{c} \approx 792\ \mathrm{Hz}$ and would call for $N_{\mathrm{add}} \in 2, 3$, a regime not evaluated here.

The channel is applied in the frequency domain as a per-subcarrier multiply of the transmitted resource grid by the channel frequency response (Sionna OFDMChannel [27]), with no cyclic prefix on the resource grid. This coincides with the cyclic-prefix OFDM (CP-OFDM) result whenever the maximum excess delay of the channel lies inside the cyclic prefix and the channel is static over one OFDM symbol; both hold for every channel evaluated at 100 ns (maximum excess delay 0.87, 1.25 and 2.06 µs for CDL-C, -D and -E against the 2.34 µs normal cyclic prefix at 30 kHz), and the channel is held constant within each symbol by construction. Phase noise and IQ imbalance are not applied on the grid: each OFDM symbol is converted to its 612 time-domain samples by an inverse fast Fourier transform without a cyclic prefix, the symbols of a slot are concatenated into one sample stream, the gNB phase noise is applied to the transmitted stream as a multiplication continuous across symbol boundaries before the channel multiply, and the UE phase noise (an independent process per receive chain) and the IQ imbalance (a per-chain conjugate mixing of the samples) to the received stream after it, each stream being converted back to the grid. The additive noise is drawn before the receive-side impairments, so it is phase-rotated and image-mixed together with the signal. Consequently inter-symbol interference does not arise in this model, inter-carrier interference comes only from the impairments, and timing offset is not modeled (residual carrier-frequency offset is treated in Section II-E). At 300 ns delay spread the maximum excess delay of CDL-C (2.6 µs) exceeds the normal cyclic prefix, which is why that condition is reported as an in-model stability check and not as a shift axis (Section V-B); the consequences for the generality of the results are stated in Section VIII-F.

The CDL models used here predate the Release-19 (Rel-19) channel-model enhancements for 7–24 GHz, whose study item was approved in December 2023 [45]; evaluation under those enhancements is left for future work (Section IX). Independent measurement validation for the cmWave regime is available from the New York University (NYU) campaigns at 6.75 GHz and 16.95 GHz, indoor [46], [47], urban outdoor [48], and angular spread [49], and from the indoor-factory work at the same frequencies [50].

### *E. RF Impairments*

Two dominant RF impairments are modeled explicitly at cmWave. First, oscillator phase noise is applied at the gNB and, independently on each receive chain, at the UE using the pole–zero phase-noise model of 3GPP TR 38.803 [51, Table 6.1.10-1], whose one-sided power spectral density (PSD) at offset frequency $\Delta f$ is

$$PSD(\Delta f) = PSD_0 \cdot \frac{\prod_k \left[1 + \left(\frac{\Delta f}{f_{z,k}}\right)^{\alpha_{z,k}}\right]}{\prod_k \left[1 + \left(\frac{\Delta f}{f_{p,k}}\right)^{\alpha_{p,k}}\right]} \tag{2}$$

with zeros $f_{\mathrm{z}} = 3\mathrm{kHz}, 550\mathrm{kHz}, 280\mathrm{MHz}$, $\alpha_{\mathrm{z}}$ = {2.37, 2.7, 2.53}, and poles $f_{\mathrm{p}}$ = {1 Hz, 1.6 MHz, 30 MHz}, $\alpha_{\mathrm{p}}$ = {3.3, 3.3, 1.0} [51]. The model is referenced to a 29.55 GHz carrier and scaled to $f_{\mathrm{c}} = 7.125\ \mathrm{GHz}$ by $20\log_{10}\left(\frac{f_{\mathrm{c}}}{29.55}\mathrm{GHz}\right) = -12.4\mathrm{dB}$; $\mathrm{PSD}_0$ = 15 dB at the reference carrier, and the UE PSD is set 3 dB above the gNB PSD to reflect the lower-cost UE oscillator. The resulting phase noise produces a common phase error (CPE) and inter-carrier interference (ICI); the receivers perform no phase tracking: the CPE of the two DMRS symbols enters the LS channel estimate and is interpolated linearly in time to the data symbols, and phase noise alone costs the classical receiver 0.09 dB at the 10% point (single-seed bring-up measurement). As the attribution of Section VII-B shows – classical IQ-imbalance compensation alone restores the 10% target – phase noise is not the dominant exploitable impairment at 256-QAM; IQ imbalance is. Second, in-phase/quadrature imbalance is parameterized by its image-rejection ratio. The target IRR is 25 dB in training and in every evaluation except the impairment-shift conditions at 20 and 35 dB (Section V-B); each receive antenna's IRR is the target plus an offset drawn once, at construction, from a zero-mean Gaussian in dB space with a 2 dB standard deviation (clamped to [5, 60] dB) from its own fixed seed, so every run at a given target shares one realization (26.9 and 25.9 dB at 25 dB, the same offsets at 20 and 35 dB), except the randomized-IRR receiver of Section V-B, whose training redraws the target and the offsets every batch; gain and phase imbalance, split equally, are obtained by bisection (≈7.8% gain and 4.5° phase for an IRR of exactly 25 dB), consistent with contemporary cmWave UE front-ends. The implemented phase-noise PSD matches the TR 38.803 model within 0.8 dB over offsets from 1 kHz to 10 MHz, and the realized IRR matches its target within 0.12 dB (mean over 100 drawn antennas). Residual carrier-frequency offset after automatic frequency control is assumed ideal and is not modeled; the impairment study isolates phase noise and IQ imbalance.

### F. Effective Received-Signal Model

Let $y_r(k)$ denote the sample received on chain r at snapshot $k$, $r = 1, \ldots, M$, with M = 2 receive chains in both configurations evaluated in this paper. The wideband SVD precoder with genie transmitter-side channel state information (CSI) is a labeled surrogate for an unimplemented practical beamformer; it is an idealized (genie-CSI, per-slot wideband) precoder applied identically for all receivers. In the primary SIMO 1×2 configuration there is no transmit beamforming and the model reduces to a per-receive-antenna scalar channel. In the secondary rank-2 configuration (256 transmit elements, 2 receive chains), the transmitter applies the top-two eigenvectors of the slot's band-averaged transmit covariance of the true channel (a per-slot wideband SVD precoder from genie CSI); no receive combiner is derived from it, and the receiver detects both layers from the two-chain received grid. The received grid presented to the receiver on chain r, before the receive-side impairments of Section II-E, is

$$y_r(k) = \sum_l h_{\mathrm{eff},r,l}(k) s_l(k) + n_r(k), \quad r = 1, \ldots, M, \tag{3}$$

where $h_{\mathrm{eff},r,l}(k)$ is the effective channel from layer l to receive chain r, equal to $h_r(k)$ in SIMO and to the precoded channel $[\boldsymbol{H}(k)\boldsymbol{W}]_{r,l}$ at rank 2, $s_l(k)$ is the symbol transmitted on layer l, and $n_r(k)$ is the noise on chain r; the terms the receiver sees beyond this model, the IQ-image, phase-noise and channel-estimation-error terms (plus, at rank 2, the inter-layer residual after LMMSE detection), form the residual, and combining across chains is part of each receiver. The classical-baseline receiver treats $h_{\mathrm{eff}}$ as the unknown to be estimated via least-squares estimation on DMRS and treats the remaining terms as AWGN with the simulator-known noise variance $\sigma_{\mathrm{n}}^2$, to which Sionna's LMMSE equalizer adds the LS channel-estimation error variance $\sigma_{\mathrm{e}}^2$. The neural receivers of Section IV learn the joint statistics of the residual terms from data, operating on the per-antenna received grid $y_r(k)$.

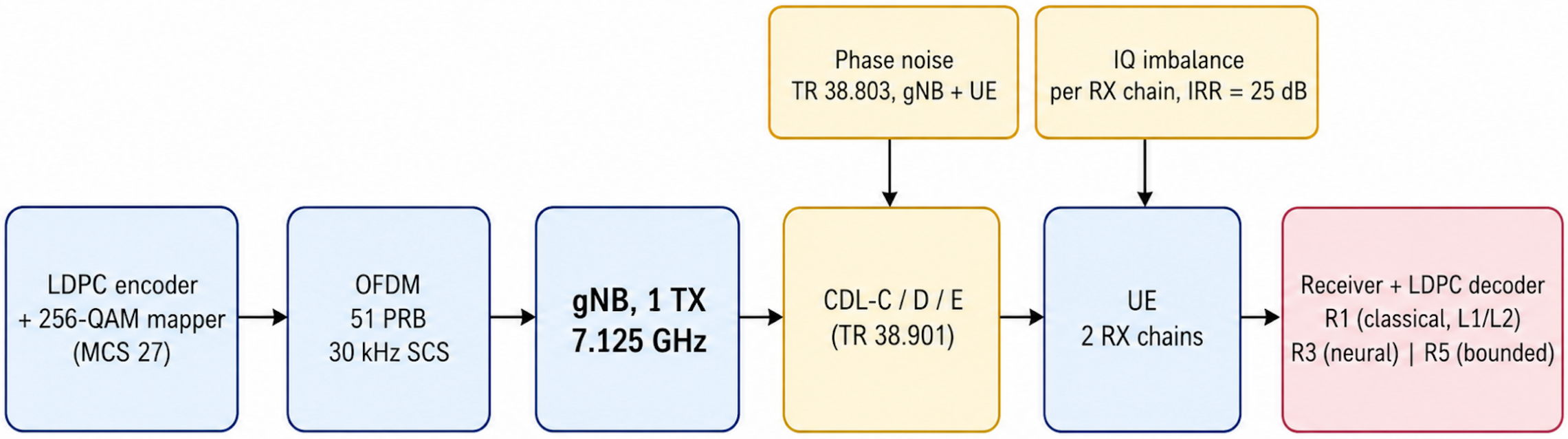

**Fig. 1. End-to-end system architecture. The gNB transmit chain feeds a CDL channel with TR 38.803 phase noise applied at the gNB and the UE and IQ imbalance at the UE receive chains; the UE forwards the received resource grid to one of the receiver variants followed by LDPC decoding. The primary configuration is SIMO 1×2; the secondary rank-2 configuration uses 256 transmit elements with per-slot wideband SVD precoding from genie CSI.**

### G. Performance Metrics

Four quantities are reported: BLER, the 10% BLER gain, inference latency (primary configuration) and, for the bounded receiver, clip statistics; effective throughput (4) and energy per bit (5) are defined for completeness but not reported. The primary quantity is block-error rate as a function of Eb/N0 (Sionna's ebnodb2no, including the DMRS overhead; per stream at rank 2) at each $(\mathrm{MCS}, \mathrm{channel}, \mathrm{receiver})$ triple. Throughout this paper the abscissa called SNR is this per-information-bit Eb/N0, the quantity tabulated in the results tables of Section VII. The second quantity, effective throughput, is defined as

$$T_{\mathrm{eff}} = R_{\mathrm{c}} \cdot Q_{\mathrm{m}} \cdot N_{\mathrm{layer}} \cdot N_{\mathrm{PRB}} \cdot 12 \cdot N_{\mathrm{sym}} \cdot (1 - \eta_{\mathrm{DMRS}}) \cdot \frac{(1 - \mathrm{BLER})}{T_{\mathrm{slot}}} \tag{4}$$

where $T_{\mathrm{slot}}$ is the slot duration (0.5 ms) and $N_{\mathrm{sym}} = 14$ is the number of OFDM symbols in the slot under the full-slot data allocation assumed in this paper, so that $T_{\mathrm{eff}}$ would be expressed in bit/s; it is not evaluated in this paper. The third quantity is the 10% BLER SNR gain relative to the classical baseline on each channel. For receiver r and channel $X \in \{\mathrm{CDL-C}, \mathrm{CDL-D}, \mathrm{CDL-E}\}$, we define $G_r(X) = \mathrm{SNR}_{10\%,\mathrm{R1}}(X) - \mathrm{SNR}_{10\%,r}(X)$, where R1 denotes the L2-real variant of Section III-E. A positive value means that receiver r reaches 10% BLER at lower SNR than R1 on the same channel. CDL-C is the training distribution, while CDL-D and CDL-E are used as out-of-distribution test channels. When needed, the OOD degradation is reported as $G_r(\mathrm{CDL-C}) - G_r(X)$. The same 10% BLER crossing, differenced between receivers, is the basis for the in-distribution / OOD comparisons and for the rank-2 classical comparison of Section VII-B.

The fourth quantity is inference latency per TTI, which we measure directly for the neural path in Section VI-B (the classical chain's latency is not measured; its compute is analytic). For the bounded receiver we additionally report clip-saturation statistics: the clip fraction (the share of bits whose LLR the projection alters), the wrong-direction share (the fraction of clipped bits for which the neural LLR's sign disagrees with the transmitted bit, i.e., the clipped corrections that were pointing toward an error), the anchor-error share (the fraction of clipped bits for which the classical LLR's sign disagrees with the transmitted bit, i.e., where anchoring to the classical value pushes toward an error), the sign agreement between the two receivers, the magnitude ratio of neural to classical LLRs, and the calibration of each LLR stream against the transmitted bits. These quantify how often the bound is active and whether it anchors to reliable information; measured values are reported in Section VII. We retain the analytic energy-per-bit expression below as a transparent floating-point-operation (FLOP)-to-energy accounting model, so that an energy figure can be derived from the analytic FLOP count of Table I once a hardware energy-per-FLOP figure is fixed; we do not report a measured energy result. The analytic form for energy per decoded bit is

$$E_{bit} = \frac{FLOP_{count} \cdot \eta_{pJ/FLOP}}{R_c \cdot Q_m \cdot N_{layer} \cdot N_{PRB} \cdot 12 \cdot N_{sym} \cdot (1-\eta_{DMRS})(1-BLER)} \tag{5}$$

Sweep points are evaluated with common random numbers across the receivers of a sweep, following the common-random-numbers variance-reduction methodology of [52]: two Monte-Carlo runs of 960 TTIs per SNR point for each evaluation condition of Section VII-C, for each of three seeds (Section V-E). The 10% BLER operating points are obtained by log-linear interpolation between adjacent sweep points.

## III. Classical Baseline Receiver Chain

This section specifies the classical baseline receiver R1 against which the neural receiver of Section IV is measured. R1 is a standard link-level chain with NR numerology and frame structure, least-squares channel estimation on DMRS with linear interpolation, LMMSE combining across the receive antennas with the simulator-known noise variance, max-log Gray LLR demapping under the AWGN equivalent-channel assumption, and 3GPP LDPC decoding per TS 38.212, built from the reference blocks in NVIDIA Sionna [27]. No non-linear equalizer, no iterative channel-estimation–equalizer feedback, and no learned component is included. Because IQ imbalance admits classical compensation, Section III-E defines a ladder of baseline variants: L1 (no IQ-imbalance compensation), L2-genie (compensation with true imbalance parameters), and L2-real (compensation with DMRS-estimated parameters). The fair baseline used throughout this paper is L2-real, and all neural-receiver gains in Section VII are reported relative to it. Three remarks on estimator fairness: (i) Sionna 1.2.2's LMMSE estimation (LS plus its LMMSE interpolator) requires a channel covariance prior that a deployed receiver does not have, so the deployed estimator is LS; (ii) the neural receiver and the classical baseline use the same LS estimator (the neural receiver on the received grid, the classical chain on the IQ-compensated grid), so the headline gain measures what the neural receiver adds to a given estimator, not what a better estimator would add to either; a stronger front end need not move the two receivers equally, and Section VII-F measures what it does for the practical-prior LMMSE front end; (iii) the LS front end is the deployed baseline, not the strongest classical estimator. To bound the estimator headroom we built two empirical LMMSE estimators for the classical chain, identical in interpolation and in everything downstream and differing only in where their prior comes from; with the oracle prior substituted, the practical chain reproduces the oracle's seed-42 in-distribution crossing exactly (Section VII-F). The oracle-prior diagnostic takes its $612 \times 612$ frequency covariance and $14 \times 14$ time covariance from true channel realizations of the evaluation channel model: 200 warm-up batches of 32 slots are drawn through the channel alone, without noise or impairments, at the start of every sweep, and the sample covariance of the resulting frequency responses is the prior; for the CDL-D and CDL-E conditions the prior is fixed to CDL-C. This is information a deployed receiver does not have. The practical-prior estimator uses only what the classical chain has: LS estimates at the DMRS positions, taken from the full link with phase noise and IQ imbalance over the neural receiver's training distribution (CDL-C, 25 dB target IRR, the training SNR distribution of Section V-A), compensated for IQ imbalance with the chain's own DMRS-estimated parameters, with the noise contribution removed from the sample covariance; the time axis is treated as static over the slot, for which, at 3 km/h and 7.125 GHz (Doppler spread about 20 Hz against a 0.5 ms slot), the Jakes correlation across the slot exceeds 0.999. That prior is fitted once from 44,800 slots, is positive semidefinite after clipping 0.007% of its eigen-mass and lies at a relative Frobenius distance of 0.067 from the oracle's seed-42 covariance, and is held fixed for every condition and seed, mismatched on the channel axis by construction. The oracle diagnostic reaches the 10% target 3.56 dB below LS in-distribution (16.94 vs 20.49 dB), 2.1 dB ahead of the unconstrained neural receiver, and is insensitive to the IRR shifts (16.93–16.96 dB across IRR 20–35, where the channel model, and hence the prior, is unchanged); with its CDL-C prior held fixed it fails outright under channel-model shift, with no 10% crossing at any swept SNR on CDL-D or CDL-E and minimum BLER over the evaluated range between 0.87 and 0.97, while the prior-free LS chain crosses near 18.6 dB and the neural receiver near 17.2 dB. The practical-prior estimator reaches 17.07 dB in-distribution (3.43 dB below LS and 2.0 dB ahead of the LS-fed unconstrained neural receiver), 17.10 and 17.07 dB at 20 and 35 dB IRR, and on CDL-D and CDL-E, where its CDL-C prior is mismatched, it does not reach the target at any swept SNR (minimum BLER over the evaluated range 0.88–0.90 and 0.97, at interior points of the sweep). Practical classical estimation is therefore bounded between the LS baseline and a matched-prior ceiling, and a practical prior fitted from pilots recovers almost all of that ceiling where its channel model holds (within 0.13–0.14 dB of the oracle) and loses it entirely where it does not. All headline comparisons use the deployed LS front end, and every neural gain in this paper is relative to that chain; the neural receiver likewise consumes LS features, so the headline comparison probes what the network adds to the deployed estimator, not architectures at equal input quality; Section VII-F reports the same architecture retrained on the practical-prior LMMSE estimate, on two conditions.

### *A. LS Channel Estimation on DMRS*

Let $\boldsymbol{Y}_{\mathrm{p}}$ denote the DMRS observations collected at the $N_{\mathrm{p}}$ pilot resource elements of a slot and let $\boldsymbol{X}_{\mathrm{p}} = \mathrm{diag}(\boldsymbol{x}_{\mathrm{p}})$ denote the diagonal matrix of transmitted DMRS symbols on those pilot REs. Under the received-signal model of equation (3) the observation reduces to $\boldsymbol{Y}_{\mathrm{p}} = \boldsymbol{X}_{\mathrm{p}} \boldsymbol{h}_{\mathrm{p}} + \boldsymbol{n}_{\mathrm{p}}$, where $\boldsymbol{h}_{\mathrm{p}}$ is the effective channel of equation (3) sampled at those REs and $\boldsymbol{n}_{\mathrm{p}}$ collects the noise and the residual IQ-image and phase-noise terms there. The baseline applies per-pilot least-squares estimation,

$$\hat{h}_p = \boldsymbol{X}_p^{-1} \boldsymbol{Y}_p \tag{6}$$

and extends it to the full resource grid by linear interpolation in frequency and time [53]; this matches Sionna’s LS channel estimator with linear interpolation [27]. The equalizer and demapper require a noise-variance input; in this work the simulator-known noise level is supplied, and the LMMSE equalizer's post-equalization effective noise drives the demapper.

### *B. Linear Equalization*

In the primary SIMO 1×2 configuration, linear equalization is per-RE LMMSE combining across the two receive chains (Sionna LMMSEEqualizer [27]), which for a single stream reduces to maximum-ratio combining with noise-variance weighting; in scalar form, $\tilde{s} = \frac{\hat{h}^{\mathrm{H}} \boldsymbol{Y}}{\|\hat{h}\|^2}$ (equal per-chain noise-plus-estimation-error variances), which is $\mathrm{Y}/\hat{\mathrm{h}}$ for one antenna, where $\tilde{s}$ is the equalized soft symbol and combining is element-wise across the resource grid. For multi-layer configurations (rank > 1), the same Sionna LMMSE equalizer is used [27]. The effective noise variance on $\tilde{s}$, $\sigma_{\tilde{s}}^2 = \left( \sum_r \frac{|\hat{h}_r|^2}{\sigma_{\mathrm{n}}^2 + \sigma_{\mathrm{e}}^2} \right)^{-1}, \sigma_{\mathrm{e}}^2 = \frac{\sigma_{\mathrm{n}}^2}{|x_{\mathrm{p}}|^2}$, where the second expression is the LS estimation-error variance per chain (Sionna LMMSEEqualizer), is passed to the demapper.

### *C. Gray Log-Likelihood-Ratio Demapping*

The demapper computes per-bit LLRs from the equalized soft symbol $\tilde{s}$ under the AWGN equivalent-channel assumption. For bit $b$ of a $Q_{\mathrm{m}}$-QAM symbol, the exact max-log LLR is

$$L_b = \frac{1}{\sigma^2{}_{\tilde{s}}} \left( min_{s \in S_0} |\tilde{s} - s|^2 - min_{s \in S_1} |\tilde{s} - s|^2 \right) \tag{7}$$

where $S_0$ and $S_1$ are the QAM constellation points corresponding to bit $b = 0$ and $b = 1$ respectively. Demapping uses Sionna's max-log demapper with the Gray-labeled TS 38.211 constellations, which evaluates (7) by exhaustive search over the constellation points rather than by a simplified per-bit demapper such as [54]. The max-log Gray demapper is near-optimal under an AWGN post-equalization channel and an accurate $\sigma_{\tilde{s}}^2$ estimate; under the impairments of Section II-E this assumption is violated, most importantly by the IQ-imbalance conjugate-image term, which couples each subcarrier with its mirror subcarrier [36] and produces non-Gaussian equalizer residuals comparable to the 256-QAM decision-region width; the demapper is then miscalibrated. Unless this term is removed by classical compensation (Section III-E), the miscalibration is a primary mechanism by which a learned receiver can improve BLER; phase noise alone is largely absorbed by the DMRS-based LS channel estimate at this operating point (0.09 dB, single-seed bring-up measurement).

### *D. LDPC Decoding*

Channel decoding uses the 3GPP LDPC codes of TS 38.212 [42] with base-graph selection per TS 38.212 [42]. Min-sum belief propagation with a fixed 25 iterations is used; a transport block is counted in error when any decoded information bit differs from the transmitted one (the code-block and transport-block cyclic-redundancy-check (CRC) fields are attached and removed per TS 38.212, but their check results are not used). The implementation is Sionna's reference LDPC decoder [27]; the measured LS-versus-perfect-CSI decomposition of Section VII-A is physically consistent.

### *E. IQ-Imbalance Compensation: The L1/L2 Baseline Ladder*

IQ imbalance is classically compensable. Writing the received frequency-domain signal on receive chain $r$ as

$$Y_r[k] = \alpha_r Y[k] + \beta_r Y^*[N - k] \tag{8}$$

the imbalance couples each subcarrier $k$ with its mirror subcarrier $N - k$ through the conjugate-image coefficient $\beta_r$. Given $(\alpha_r, \beta_r)$, the 2×2 mirror-pair inverse

$$\hat{Y}[k] = \frac{\alpha_r^* Y_r[k] - \beta_r Y_r^*[N - k]}{|\alpha_r|^2 - |\beta_r|^2} \tag{9}$$

removes the impairment exactly. Three baseline variants are defined accordingly. L1 applies no compensation. L2-genie applies the inverse with the true $(\alpha_r, \beta_r)$ realized by the impairment generator and upper-bounds what classical compensation can achieve. L2-real estimates one coefficient per receive chain from the DMRS of the slots processed together (eight slots per batch in the LS-chain and rank-2 sweeps, 32 in the LMMSE arms), the conjugate-image coefficient, by least squares (a first-pass LS channel estimate is smoothed by channel-impulse-response truncation and the DMRS residual is fitted against the conjugate-mirror product), and the 2×2 mirror-pair inverse (9) is then applied with this estimate in place of $\beta_r$ and with $\alpha_r = 1$; the direct-path gain is not estimated, the per-chain complex gain that the inverse leaves is absorbed by the subsequent LS channel estimate, and nothing else in the chain changes.

The ladder isolates what compensation buys and what estimation costs. At the 256-QAM operating point of Section VII, L1 does not reach 10% BLER; its minimum over the evaluated SNR range, reached at the top of the sweep, is ≈0.82 under the combined impairments, while both L2 variants reach the target cleanly. L2-real matches L2-genie to within Monte-Carlo noise (20.54 vs 20.55 dB, single-seed bring-up measurement). At rank-2 the corresponding comparison is measured directly in Section VII-B: DMRS-estimated compensation costs 0.21 dB relative to the genie-aided bound at the 10% target, indicating that DMRS-based estimation of the imbalance parameters is not a bottleneck at the operating point (the residual above 10 dB is reported in Section VII-B). L2-real is therefore the fair classical baseline used throughout: it is implementable in a real receiver, requires no genie knowledge of the imbalance parameters, and is given the compensation that IQ imbalance classically admits.

## IV. Neural Receiver Architectures

Two receiver variants are specified on top of the classical baseline of Section III, building on the broader learned-receiver and learned-equalization literature [55], [56]. R3 is an unconstrained DeepRx-style convolutional receiver; R5 is the bounded-deviation receiver obtained by projecting the trained R3 onto a LLR-deviation envelope around the classical LLRs at inference. Each is defined by where in the classical chain it replaces a block, what input it receives, and whether it has an explicit bounded deviation from the classical baseline. A companion paper by the corresponding author [57] addresses the same silent-failure risk for the NR physical uplink shared channel (PUSCH) with a discrete detect-and-rollback receiver, also labeled R5, that selects per slot between a classical receiver and a pretrained DeepRx-style MathWorks model, evaluated on a 3.5 GHz link under calibration drift. The two studies share the R1/R3/R5 labeling and the ln4 safety budget but differ in mechanism and setting: [57] switches between whole receivers per slot, whereas this paper clips each bit's LLR, with an exact rollback identity, on a 7.125 GHz cmWave link with a custom-trained Sionna model under IQ-imbalance impairment shift. The two mechanisms are complementary realizations of the same bounded-deviation principle and, being defined on the LLRs, are not specific to either link direction. Here R5 denotes the continuous per-bit clip defined below. A more conservative variant that learns only the channel estimator, and a more expressive attention-based receiver, were not part of the measured campaign and are left for future work.

### *A. R3: DeepRx-Style Fully Convolutional Neural Equalizer-and-Demapper*

R3 is a DeepRx-style [12] pre-activation residual convolutional neural network (CNN): layer normalization over channels, a rectified linear unit (ReLU) and a plain $3 \times 3$ convolution, twice per block, with an identity skip, 11 residual blocks of 128 filters, approximately 3.28 million parameters. Its input comprises the received resource grid (real and imaginary components per receive chain), the LS channel estimate, the DMRS mask, the base-10 logarithm of the noise variance, and a conjugate-mirror feature: the complex conjugate of the received grid at the mirror subcarrier, $Y^*[(N - k) \bmod N]$, with $N = 612$ the subcarrier count of the grid, per receive chain. The mirror feature is load-bearing: the IQ-imbalance image term couples subcarriers $k$ and $N - k$, a separation far outside the local receptive field of a convolutional stack, and without this input the network cannot compensate the impairment. R3 takes the uncompensated received grid (no classical IQ-imbalance compensation precedes it) and replaces the compensation, equalizer and demapper of the classical chain with the learned CNN, outputting per-bit LLRs directly. The LDPC decoder downstream is unchanged. R3 is trained with a focal binary-cross-entropy loss on the transmitted coded bit sequence (Section V). It does not have a safety property: nothing in the architecture guarantees that R3 will not be worse than the classical baseline, and Section VII-C shows a regime where it is catastrophically worse. This is the reference learned architecture from which R5's bounded version is constructed.

### *B. R5: Bounded-Deviation Projection with Exact Classical Fallback*

R5 is the primary architectural contribution of this paper. The design problem is the following: we want a receiver that captures as much of R3's in-distribution gain as possible while constraining its deviation from the classical LLR output under distribution shift and reverting exactly to the classical baseline as a configuration state, $\Delta_{\max} = 0$, effective on the next TTI processed under it. The solution is structural (Fig. 2): R5 computes LLRs as an additive residual on top of the classical LLRs produced by the fair classical baseline (L2-real, Section III-E), with the residual passed through a hard clip to a bounded envelope $\pm\Delta_{\max}$.

Formally, let $\boldsymbol{L}_{\mathrm{c}}$ denote the vector of per-bit LLRs produced by the fair classical baseline chain (LS channel estimation, IQ-imbalance compensation per Section III-E, LMMSE combining, Gray demapping; the L2-real variant) and let $\boldsymbol{\Delta L}_\theta$ denote the output of a neural network with parameters $\theta$ that accepts as input the same inputs (received resource grid, LS channel estimate, DMRS mask, noise level, and conjugate-mirror feature) as R3. The R5 LLR output is

$$\boldsymbol{L}_{R5} = \boldsymbol{L}_c + clip(\boldsymbol{\Delta L}_\theta, \pm\Delta_{max}) \tag{10}$$

where $\mathrm{clip}(x, \pm c) = \max(-c, \min(x, c))$ is the element-wise hard clip. In this paper the residual is realized at inference from the already-trained R3 network of Section IV-A: $\boldsymbol{\Delta L}_\theta = \boldsymbol{L}_{\mathrm{R3}} - \boldsymbol{L}_{\mathrm{c}}$, so that equation (10) is exactly the element-wise clipping of the R3 LLRs to the envelope $[\boldsymbol{L}_{\mathrm{c}} - \Delta_{\max}, \boldsymbol{L}_{\mathrm{c}} + \Delta_{\max}]$. No additional training is required: the construction is a projection of a trained receiver onto a LLR-deviation envelope around the classical baseline, and the bound $\Delta_{\max}$ is a pure inference-time parameter that can be changed per TTI without touching the network. Trained-residual variants with a bounded residual head were explored during development and superseded by the inference-time projection, whose endpoints are exact by construction.

This construction has two architectural properties. First, the bound has exact endpoints: at $\Delta_{\max} = 0$ the clipped residual vanishes elementwise and $\boldsymbol{L}_{\mathrm{R5}} = \boldsymbol{L}_{\mathrm{c}}$ bit-for-bit, the classical baseline is recovered exactly, and as $\Delta_{\max} \to \infty$ the clip is inactive and $\boldsymbol{L}_{\mathrm{R5}} = \boldsymbol{L}_{\mathrm{R3}}$ exactly, the unconstrained receiver is recovered. Both endpoints are verified numerically at the production configuration of Section VII, with maximum absolute LLR difference equal to zero at floating-point precision. Second, by the action of the clip, for any input grid and any value of the trained parameters, the output deviation from the classical LLRs is uniformly bounded: $|\boldsymbol{L}_{\mathrm{R5}}(i) - \boldsymbol{L}_{\mathrm{c}}(i)| \leq \Delta_{\max}$ elementwise. This is an $\ell_\infty$ bound on the LLR deviation; it does not impose a global Lipschitz constraint on the learned mapping nor on the bit-error or block-error rate, which depend on subsequent LDPC decoding and are characterized empirically in Section VII. We formalize the bound and the $\Delta_{\max} = 0$ fallback as Theorem 1 below.

*Theorem 1 (Bounded LLR Deviation and Exact Fallback). For any received resource grid $\boldsymbol{y}$ and any neural-receiver parameter setting $\theta$, the R5 output of equation (10) satisfies the elementwise bound*

$$\|\boldsymbol{L}_{\mathrm{R5}} - \boldsymbol{L}_{\mathrm{c}}\|_\infty \leq \Delta_{\max} \tag{11}$$

*Furthermore, at $\Delta_{\max} = 0$ the output reduces to $\boldsymbol{L}_{\mathrm{R5}} = \boldsymbol{L}_{\mathrm{c}}$ bit-for-bit for every $\theta$ and every residual $\boldsymbol{\Delta L}_\theta$ (exact fallback); the same identity holds at any $\Delta_{\max}$ whenever $\boldsymbol{\Delta L}_\theta \equiv 0$. If for any bit index $i$ the classical LLR satisfies $|\boldsymbol{L}_{\mathrm{c}}(i)| > \Delta_{\max}$, then $\mathrm{sign}(\boldsymbol{L}_{\mathrm{R5}}(i)) = \mathrm{sign}(\boldsymbol{L}_{\mathrm{c}}(i))$: the residual cannot flip the hard decision on bits for which the classical LLR magnitude exceeds the clip envelope.*

**Proof:** The bound follows directly from the elementwise hard clip in equation (10): for each bit index $i$, $\mathrm{clip}(\boldsymbol{\Delta L}_\theta(i), \pm\Delta_{\max})$ lies in $[-\Delta_{\max}, +\Delta_{\max}]$ by definition, and $\boldsymbol{L}_{\mathrm{R5}}(i) - \boldsymbol{L}_{\mathrm{c}}(i) = \mathrm{clip}(\boldsymbol{\Delta L}_\theta(i), \pm\Delta_{\max})$, so $|\boldsymbol{L}_{\mathrm{R5}}(i) - \boldsymbol{L}_{\mathrm{c}}(i)| \leq \Delta_{\max}$. The exact fallback follows because the clip to the interval $[-0, 0]$ is identically zero, so $\boldsymbol{L}_{\mathrm{R5}} = \boldsymbol{L}_{\mathrm{c}}$ for any residual; the $\boldsymbol{\Delta L}_\theta \equiv 0$ case follows by substitution. The sign-preservation result follows from the triangle inequality: if $|\boldsymbol{L}_{\mathrm{c}}(i)| > \Delta_{\max}$ then $|\boldsymbol{L}_{\mathrm{R5}}(i)| \geq |\boldsymbol{L}_{\mathrm{c}}(i)| - \Delta_{\max} > 0$ with the same sign as $\boldsymbol{L}_{\mathrm{c}}(i)$.

Remark (scope of the guarantee). Theorem 1 provides two properties central to deployment, together with the sign-preservation result: (i) a per-bit worst-case certificate – no LLR may deviate from its classical value by more than $\Delta_{\max}$ – and (ii) an exact fallback – at $\Delta_{\max} = 0$ the receiver is the classical receiver, bit for bit. It does not provide an end-to-end BLER guarantee: LDPC decoding is a non-linear function of the LLR vector, so a bounded per-bit deviation does not by itself bound the decoded-block outcome. BLER behavior under the bound is therefore an empirical question, and Section VII answers it in both directions: the bound preserves most of the neural gain under nominal conditions, but its BLER is not monotone in $\Delta_{\max}$ away from the nominal condition – at 35 dB IRR intermediate settings outperform both endpoints – and at 20 dB IRR the $\Delta_{\max} = \ln 16$ setting is within noise of the classical baseline, its sign not resolvable at $n = 3$.

Remark (dependence on the classical reference). The bound is relative: it caps the deviation from $\boldsymbol{L}_{\mathrm{c}}$, whatever $\boldsymbol{L}_{\mathrm{c}}$ is worth. If the classical chain is itself degraded, by channel-estimation error or by imperfect impairment compensation, the envelope moves with it, and at a tight $\Delta_{\max}$ the bounded receiver inherits the degradation; the construction certifies the distance from the reference, not the reference. This is the intended behavior of a fallback anchored to the standardized receiver: the operator's classical baseline is the quantity being protected, not an oracle. The dependence is visible in the clip diagnostics of Section VII-C ($\Delta_{\max} = \ln 4$, seed 42, pooled over each sweep): on every bit where the classical magnitude exceeds $\Delta_{\max}$ the bounded receiver's decision is the classical one by construction, so a confident but wrong classical decision cannot be overridden, and in distribution that reverses 1.7 million correct neural decisions to the classical receiver's wrong ones (0.18% of clipped bits). A reference that is confidently wrong more often would cost more; how much depends on where the two receivers disagree and on the decoder, and was not evaluated. The evaluated conditions degrade the reference only mildly: at 20 dB IRR the DMRS-estimated compensation operates on an impairment 5 dB more severe than the training target, yet the classical chain moves by 0.05 dB (20.49 to 20.54 dB, Section VII-C) and the share of clipped bits on which its sign is wrong is unchanged at 0.55%; the bounded receiver at $\Delta_{\max} = \ln 4$ remains 0.35 dB below it. A classical chain degraded beyond these conditions, by a worse estimator or a mis-compensated impairment, was not evaluated.

A companion study [57] proves a complementary impossibility result under the same $\ln 4$ budget: a bounded correction added to a neural receiver's output cannot recover a bit on which that receiver is confidently wrong, because a perturbation bounded by $\Delta_{\max}$ cannot flip an LLR whose magnitude already exceeds $\Delta_{\max}$. Theorem 1 is the same inequality with the opposite anchor. R5 clips toward the classical LLRs $\boldsymbol{L}_{\mathrm{c}}$ rather than correcting the network output, so the bound is protective rather than limiting: where the classical receiver is confident, the network cannot override it. The discrete detect-and-rollback of [57] and the continuous clip used here are two realizations of one principle, anchoring the bounded operation to the standardized classical receiver.

To probe whether the projection is specific to the front end it was developed on, we apply the identical clip to a deliberately degraded second architecture: a 10-input-channel variant trained without the conjugate-mirror feature, structurally distinct by construction. On its own this receiver is unusable: it does not reach the 10% BLER target at any swept SNR, with a minimum block-error rate over the evaluated range of 0.396 (cross-seed standard deviation 0.012), reached at 24 dB, the top of the sweep, on each of three seeds (seed 42 over 16–24 dB, seeds 43 and 44 over 22–24 dB). In the $\Delta_{max}$ ladder (seed 42, paired), every finite bound tested (ln 2, ln 4, ln 8, ln 16) restores a working receiver, cutting the minimum block-error rate over the evaluated range by a factor of 30 to 37 (from 0.41 to 0.011–0.014), with an interior optimum at $\Delta_{max} = \ln 4$, 0.260 dB better than the classical baseline. This is a controlled stress demonstration of the mechanism's limit, not a deployment scenario: it shows the guarantee and the rescue behavior are properties of the projection, not of one trained network.

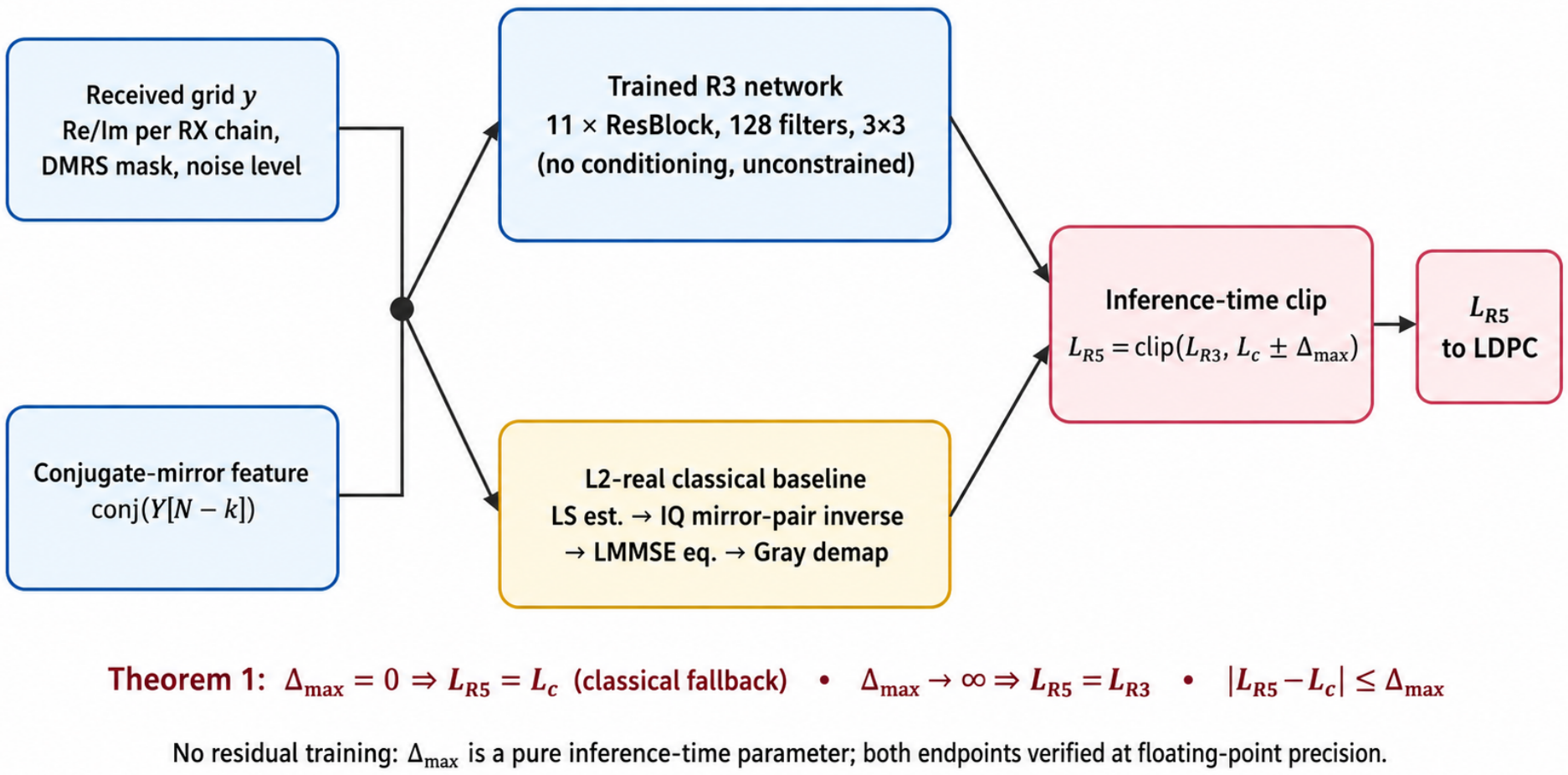

**Fig. 2. R5 bounded-deviation receiver. The trained R3 network produces $L_{R3}$ and the fair classical baseline (L2-real) produces $L_c$; the per-bit residual $L_{R3} - L_c$ is hard-clipped to $\pm\Delta_{max}$ and added back to $L_c$, which is equivalent to clipping $L_{R3}$ to the envelope $[L_c - \Delta_{max}, L_c + \Delta_{max}]$. $\Delta_{max} = 0$ recovers the classical baseline exactly (Theorem 1) and $\Delta_{max} \to \infty$ recovers R3 exactly; the clip enforces $|L_{R5} - L_c|_\infty \le \Delta_{max}$ for all inputs.**

## V. Training Methodology

This section specifies how the receivers of Section IV are trained and evaluated. Training data are generated on the fly, and evaluation uses common random numbers across the receivers of a sweep to enable paired comparison. The central methodological choice, training on CDL-C at a fixed impairment level and evaluating both on unseen channels (CDL-D, CDL-E) and at unseen impairment levels, turns the evaluation into a two-axis distribution-shift study rather than a point evaluation [13]. A receiver that cannot survive this protocol is not deployable in an operator network regardless of its in-distribution performance.

### *A. Data Generation and Augmentation*

Training examples are generated on the fly in Sionna [27] under the system model of Section II; no dataset is stored. Each example is one PDSCH slot in the primary configuration: MCS 27 (256-QAM), 51 PRBs, one additional DMRS position, on the full-symbol pilot grid of Section II-B, UE speed 3 km/h, CDL-C, SIMO 1×2, with the SNR of each training step set to the mean of 32 draws from a normal distribution centered at 22 dB with standard deviation 3 dB, clipped to [16, 28] dB, so that all slots of a step share one SNR and the realized per-step SNR is concentrated near 22 dB (mean 22.0 dB, standard deviation 0.51 dB, range 20.0–24.1 dB over training), about 1.5 dB above the classical baseline's 10% operating point. Phase noise and IQ imbalance per Section II-E are applied to every example, with the target image-rejection ratio fixed at 25 dB during training and with the per-antenna draw of Section II-E; the impairment-shift evaluation of Section VII-C deliberately moves this parameter at test time. The training target is the transmitted coded bit sequence (after the imitation phase of Section V-C, whose target is a demapper's LLRs).

### *B. Distribution-Shift Protocol*

For each receiver and each test condition, the primary reported metric is the 10% BLER operating point and its gain relative to the fair classical baseline L2-real (Section III-E). Two shift axes are evaluated, each moved alone with the other held at its training value. A further condition applies both shifts at once, CDL-D at 20 dB IRR, to test whether they interact. On the channel axis, CDL-C is the training distribution and CDL-D and CDL-E are out-of-distribution test channels. On the impairment axis, the IQ-imbalance level is moved from the training value of 25 dB image-rejection ratio to 20 dB (more severe) and 35 dB (milder) at test time. R5 bounds the LLR deviation from the classical baseline by construction (Theorem 1); whether the bound costs or protects depends on the axis, and this is evaluated empirically in Section VII-C and through the $\Delta_{max}$ sweep in Section VII-D. We acknowledge that CDL-D and CDL-E remain parametric 3GPP channel models and not measured channels; validation of the bounded-receiver claim against field-measured cmWave channels is left for future work.

Separately from these two axes, a third condition holds both fixed and triples the RMS delay spread of CDL-C from the 100 ns training value to 300 ns. This is a stability check within the frequency-domain channel model rather than a third shift axis: the channel is applied as a per-subcarrier multiply with no cyclic prefix, so intersymbol interference from delay spread exceeding the cyclic prefix cannot arise, and DMRS occupies every subcarrier of the two DMRS symbols, so the LS channel estimate needs no frequency interpolation; the one delay-limited stage is the impulse-response truncation inside L2-real's IQ-imbalance fit (16 taps), which discards 3.26% of the channel power at 300 ns against 0.09% at 100 ns. It is reported on that basis in Section VII-C.

To test whether the impairment axis can simply be trained away, a matched pair of receivers is trained under identical settings differing only in the image-rejection ratio seen during training: one at the fixed 25 dB value of Section V-A, the other with the target ratio redrawn per batch from a uniform distribution over [20, 40] dB, with a fresh per-antenna draw about it (Section II-E), the realized targets, checked on the first 4,000 of the training sequence's 31,250 draws, following the uniform law (Kolmogorov-Smirnov statistic 0.015) and spanning 15.0–44.4 dB with the per-antenna draw. Both are trained here under fully recorded configurations, and the pair is compared only with itself, never with the R3 model evaluated elsewhere in this paper; R3" also serves as the LS-fed reference of Section VII-F. The outcome is reported in Section VII-C.

### *C. Loss Functions*

R3 is trained with a focal variant of binary cross-entropy on the output LLRs; the underlying per-bit cross-entropy core, averaged over the coded bits of all slots in a step, is $L = -\frac{1}{|B|} \Sigma_b \, [y_b \log \sigma(L_b) + (1 - y_b) \log \sigma(-L_b)]$ where $y_b \in \{0, 1\}$ are the ground-truth coded bits, $|B|$ their number in the step, $L_b$ the output LLRs, and $\sigma(\cdot)$ the logistic function. The focal variant multiplies each per-bit term by $(1 - p_b)^{\gamma}$ with focusing parameter $\gamma = 2$, where $p_b$ is the probability the network assigns to the correct bit; at code rate 0.926 most bits are decoded correctly early in training, and the weighting concentrates gradient mass on the hardest bits. A short imitation phase, the first 10% of the budget, pretrains the network with mean-squared error (both LLR sets clipped to ±30) against the LLRs of an a posteriori probability (APP) demapper applied after LMMSE equalization with the true channel response, computed on the same impaired grid. R5 requires no training of its own: it is an inference-time projection of the trained R3 (Section IV-B), so no gradient flows through the clip and no straight-through estimator is required.

### *D. Optimizer, Scheduler, and Curriculum*

R3 is trained with Adam [58] at an initial learning rate of $10^{-3}$, held constant during the imitation phase and cosine-decayed to $10^{-5}$ over the focal phase, with global gradient-norm clipping at 5.0, on a budget of one million codewords generated on the fly as in Section V-A. No learning-rate warmup, weight decay [59], warm restarts [60] or mixed precision [61] is used; the only schedule is the cosine decay over the focal phase. The curriculum is the two-phase scheme of Section V-C: imitation pretraining for roughly the first 10% of the budget, focal binary cross-entropy thereafter. For R5, the clip envelope $\Delta_{\max}$ is a pure inference-time parameter and is swept over $\{\ln 2, \ln 4, \ln 8, \ln 16, \infty\}$ nats, corresponding to maximum factors of 2, 4, 8, 16 and unbounded on the posterior odds of any bit, without any retraining; the sweep cost is evaluation only.

### *E. Training Compute Budget*

All training and evaluation in this paper run on a single workstation with an NVIDIA RTX 6000 Ada graphics processing unit (GPU) (48 GB). Training R3 for one million codewords takes approximately 4.3 hours; the R5 $\Delta_{\max}$ sweep requires no training and is pure inference: the whole ladder is decoded in the same sweep as L2-real and R3, about 17 minutes per SNR point. The matched pair of Section V-B adds two further training runs at the same budget, approximately 8.7 hours in total, together with 36 evaluation sweeps of about 2.5 hours each. The LMMSE-fed receiver of Section VII-F adds three training runs of about 13.4 hours each and 18 evaluation sweeps. The total compute behind the reported results, including the training of every receiver whose results are reported and the matched-pair side experiment of Section V-B, is approximately 320 GPU-hours of card occupancy, with a further 46 central-processing-unit (CPU) hours for the offline fusion sweeps of Section VII-E and the clip diagnostics of Section VII-C, which run from stored LLRs, for fitting the practical prior of Section III, and for their gate checks; the TensorRT measurements of Table II are not included, and every result is reproducible on a single workstation.

Reproducibility. Each sweep point of the conditions of Section VII-C is evaluated with two Monte-Carlo runs of 960 TTIs each (1,920 transport blocks per SNR point) for each of three seeds. Random seeds are reset deterministically, and within each sweep every receiver sees the same channel, noise and impairment realizations (common random numbers), enabling paired comparison with reduced variance [52]. Re-running a recorded sweep reproduces its output files byte for byte (the one exception is the oracle-prior LMMSE diagnostic, whose sample-starved 20 dB sweep point varies between executions while its other points and its crossing do not); 12 of the sweeps reported here were re-run with that result. Comparisons between arms simulated through different script paths (the uncompensated classical receiver, the impairment-free reference and the LMMSE estimator arms) are not paired, and their differences carry the root-sum-square of the arms' cross-seed standard deviations, a conservative cross-seed dispersion rather than a standard error. The cross-seed spreads of the two-axis and matched-pair tables of Section VII-C vary the transmitted bits, the channel, the noise and the phase noise; the per-antenna IQ-imbalance realization is drawn from its own fixed seed and is the same in every evaluation run. The 10% BLER operating points are obtained by log-linear interpolation between adjacent sweep points; a point with no block error enters the interpolation as half a block (0.5/1,920). The exact Sionna (1.2.2), TensorFlow (2.16.2), and CUDA versions, the GPU hardware, all training and evaluation hyperparameters, random seeds, and the post-processing scripts that generate every figure and table of Section VII will be released in a public repository upon acceptance.

## VI. Complexity, Latency, and Energy Analysis

A learned-receiver gain that cannot fit within the TTI budget or that doubles the decoded-bit energy is not a deployable gain. This section develops the complexity and memory accounting for the receivers of this paper analytically, and states the latency position plainly: with deployment-grade optimization, the DeepRx-class convolutional backbone's GPU compute fits the 0.5 ms slot budget for the evaluated 51-PRB allocation on workstation-class accelerator hardware representative of artificial-intelligence radio-access-network (AI-RAN) inline acceleration, while full-carrier and UE-silicon inference remain open (Section VI-B). A measured GPU inference latency is reported there; energy per decoded bit is not measured.

### *A. Per-TTI Floating-Point Operation Count*

Per-TTI floating-point operation counts are computed analytically from the architecture. For the classical baseline, LS estimation and LMMSE combining are linear in the number of pilot and data resource elements, and the dominant cost is the LDPC decoder at approximately 15 FLOP per coded bit per iteration across 25 iterations, on the order of $10^7$–$10^8$ FLOPs per TTI at the primary configuration. For the CNN-based receivers (R3, and R5 which shares R3's network), the FLOP count per layer is

$$FLOP_{layer} = 2 \cdot C_{in} \cdot C_{out} \cdot K_f \cdot K_t \cdot N_f \cdot N_t \quad (12)$$

summed over layers, where $K_f = K_t = 3$ are the kernel dimensions, $C_{in}$ and $C_{out}$ the channel counts, and $N_f$ and $N_t$ the output feature-map dimensions in frequency and time. At the primary configuration (51 PRBs, 612 subcarriers × 14 symbols), the 11-block, 128-channel network of Section IV-A evaluates to approximately $5.6 \times 10^{10}$ FLOPs per TTI. Table I summarizes the FLOP and parameter counts.

**TABLE I**
**PER-TTI FLOP COUNT AND PARAMETER COUNT BY RECEIVER AT THE PRIMARY CONFIGURATION (51 PRB, 30 kHz SCS, 14 SYMBOLS).**

| Receiver | Per-TTI FLOP (51 PRB) | Parameters |
| --- | --- | --- |
| R1 (classical, L1/L2-real) | ~$10^7$–$10^8$ (analytic, LDPC-dominated) | none (no learned parameters) |
| R3 (neural, 11×128 + mirror) | $\approx 5.6 \times 10^{10}$ | 3.28 M |
| R5 (R3 clipped to L2-real $\pm \Delta_{max}$) | $\approx 5.6 \times 10^{10}$ (shares R3) | 3.28 M (shared with R3) |

(a) FLOP counts are analytic: neural rows from equation (12), the classical row from the LDPC estimate of Section VI-A.
(b) R5 shares R3's weights; the clip and the classical chain add negligible cost.

### *B. Inference Latency on NVIDIA RTX 6000 Ada*

The neural detection path of Section IV-B requires approximately $5.6 \times 10^{10}$ floating-point operations per 0.5 ms slot (Table I), a sustained rate of roughly 112 tera-FLOP per second (TFLOP/s) for the neural path alone, before LDPC decoding. Rather than leave this as an analytic estimate, we measure the realized inference latency directly. Table II reports the per-slot latency of the trained R3 backbone on an NVIDIA RTX 6000 Ada at batch one (the per-slot online case), the TensorRT rows timed with CUDA events and the TensorFlow row as the profiler's kernel window (note to Table II). R5 shares this network; the clip adds negligible cost, and the classical R1 chain, roughly three orders of magnitude lighter in compute (Table I), runs in a path whose latency is not measured, so the latency reported here is that of the neural path.

An unoptimized TensorFlow implementation runs at 2.65 ms per slot (GPU kernel window), 5.3 times the slot budget. A TensorRT [62] 32-bit floating-point (FP32) engine, applying kernel fusion and graph optimization, reaches 1.25 ms (2.5 times the budget) while matching the FP32 TensorFlow block-error rate. A mixed-precision engine, with the convolutions in 16-bit floating point (FP16) and the numerically-sensitive normalization and output layers retained in FP32, reaches 0.43 ms per slot – within the 0.5 ms slot budget (0.87 times) – for the conv backbone's GPU compute at 51 PRB, excluding LDPC decoding, host-device transfers and feature preparation, measured on a workstation GPU rather than UE silicon. It reproduces the FP32 block-error rate to within 0.05 dB at the 10% BLER operating point, so the 1.44 dB gain is preserved. A naive all-FP16 engine is equally fast (0.40 ms) but shifts the operating point by about 0.5 dB and introduces a high-SNR error floor, so precision must be assigned per layer rather than globally; 8-bit integer (INT8) arithmetic gives no further latency benefit at batch one, where the small network is launch- and memory-bound rather than arithmetic-bound. Batched inference with the all-FP16 engine sustains approximately 2,700 slots per second (peak at batch four), above the 2,000 slots per second real-time slot rate; the mixed-precision engine was timed at batch one only. This measurement is a 51-PRB accelerator-feasibility result, not a full-band or endpoint-feasibility claim: the convolutional cost scales with the number of resource elements, so a 100 MHz or 200 MHz carrier would raise the per-slot compute by roughly two to four times and would require either a proportionally faster accelerator or model compression beyond what is reported here.

These figures are for a deployment-grade engine at the 51-PRB allocation of this paper on accelerator-class hardware; they are not comparable with complexity figures reported for unoptimized or full-band DeepRx-class implementations [12], [56]. Two caveats bound the result. First, these are GPU compute latencies (CUDA events for the TensorRT rows, the profiler's kernel window for the TensorFlow row); they exclude host-device transfer and LDPC decoding and assume the received grid is resident on the accelerator. Second, and more consequentially, the RTX 6000 Ada is workstation-class accelerator hardware representative of AI-RAN inline acceleration (the NVIDIA Aerial class [63], [64]), not of UE silicon, which has far less compute. Meeting the slot budget here therefore demonstrates feasibility on workstation-class hardware representative of AI-RAN inline acceleration, not on the handset; real-time inference on UE silicon remains open. This residual uncertainty is not removed by the bound: the classical LLR vector remains available in the R5 path; deadline-triggered selection and scheduler timing are not evaluated here (Section VIII-C).

**TABLE II**
**PER-SLOT COMPUTE (ANALYTIC) AND INFERENCE LATENCY (MEASURED FOR THE NEURAL PATH) BY RECEIVER (51 PRB, SIMO 1×2, MCS 27, NVIDIA RTX 6000 Ada).**

| Receiver | Per-TTI FLOP | Latency/slot | × 0.5 ms slot | Accuracy |
| --- | --- | --- | --- | --- |
| R1 classical (L1 / L2-real) | ~$10^7$–$10^8$ (analytic, LDPC-dominated) | not measured† | – | exact |
| R3 / R5, TensorFlow (FP32, unoptimized) | ~$5.6×10^{10}$ | 2.65 ms | 5.3× | reference |
| R3 / R5, TensorRT FP32 | ~$5.6×10^{10}$ | 1.25 ms | 2.50× | lossless |
| R3 / R5, TensorRT FP16 | ~$5.6×10^{10}$ | 0.40 ms | 0.80× | −0.5 dB |
| R3 / R5, TensorRT mixed-precision | ~$5.6×10^{10}$ | 0.43 ms | 0.87× | lossless |

† R1 latency is not measured; its compute is the analytic LDPC-dominated figure of Table I. Neural figures are GPU compute latency, excluding host↔device I/O and LDPC decoding (TensorRT rows: CUDA events, batch one; TensorFlow row: profiler kernel window of the backbone call at batch 1, of which 2.34 ms is GPU busy time, the remainder host launch latency); “mixed-precision” keeps convolutions in FP16 and the normalization and output layers in FP32.

### *C. Memory Footprint*

Memory footprint is reported as two quantities: the number of trainable parameters (Table I), and the cumulative model weights on disk, which bound the over-the-air model-update size for Open Radio Access Network (O-RAN) AI/ML workflows. R5 shares R3's weights, approximately 3.28 million parameters, or about 3.3 MB at INT8, a size compatible with over-the-air model distribution within the O-RAN AI/ML workflow [65].

### *D. Energy per Decoded Bit*

Energy per decoded bit is not measured in this paper. Any figure derived from the analytic FLOP counts of Table I and an assumed per-FLOP energy would inherit the unresolved hardware question of Section VI-B, so we report none. Once the latency question is settled on workstation-class accelerator hardware representative of AI-RAN inline acceleration, energy per decoded bit should be measured on that platform; the FLOP accounting of Table I is the input such a measurement will need.

### *E. Deployment Placement and O-RAN/3GPP Lifecycle Context*

The placement of the receiver follows the link it serves: a downlink receiver executes at the UE, while an uplink receiver of the same construction executes at the operator-controlled gNB. The instance evaluated in this paper is a downlink receiver and is therefore architecturally a UE-side function; the discussion below treats that case, and the operator-side mirror for an uplink deployment follows directly because the bounded-deviation and rollback properties are identical. Within the 3GPP/O-RAN system view, the radio access network (RAN) elements that the operator directly controls are the centralized unit (CU), the distributed unit (DU), and the radio unit (RU); the UE is provided by an independent manufacturer, and any AI/ML capability resident at the UE is delivered via the UE vendor's implementation rather than by operator-side deployment. The operational relevance of an operator perspective on a UE-side learned receiver is therefore in the operator-coordinated AI/ML lifecycle described by 3GPP TR 38.843 [28] and the O-RAN AI/ML working group [65]: the operator participates in model training data curation, performance-monitoring infrastructure, and over-the-air model update procedures as those frameworks describe them, while inference itself executes at the UE. The architectural properties of R5, exact rollback to the classical receiver and bounded LLR deviation by construction, translate into concrete UE-vendor deployability: a UE vendor implementing R5 can certify the bounded-deviation property as a static architectural guarantee independent of the trained-weight values, and can implement a rollback path (setting $\Delta_{\max}$ to zero, effective on the next TTI processed under it) as a configuration-level primitive without requiring a model swap. These are the properties that make a learned receiver auditable and recoverable in deployment.

## VII. Measured Simulation Results

This section reports the measured results. All numbers derive from the sweeps specified in Section V-E: two Monte-Carlo runs of 960 TTIs per SNR point, common random numbers across the receivers of a sweep, and 10% BLER operating points obtained by log-linear interpolation.

### *A. Simulation Setup and Baseline Sanity*

The simulation setup follows Section II: carrier 7.125 GHz, SIMO 1×2 primary configuration, MCS 27 (256-QAM, code rate 948/1024), 51 PRBs, one additional DMRS position, UE speed 3 km/h, CDL-C with 100 ns delay spread, 3GPP LDPC per TS 38.212, Sionna 1.2.2 as the link-level simulator, and the impairment models of Section II-E (TR 38.803 phase noise; IQ imbalance at a target IRR of 25 dB unless stated otherwise). Physical sanity of the baseline was established during simulator bring-up: BLER is monotone in SNR with the expected waterfall; the measured maximum-ratio-combining (MRC) gain of the 1×2 configuration, taken at bring-up on an AWGN channel at MCS 19 over 273 PRBs without impairments, is 2.78 dB against the theoretical 3 dB;

and the LS-estimation penalty against perfect CSI decomposes in a physically consistent way (Section III-D). Table III collects the simulation parameters of the primary configuration.

**TABLE III**
**SIMULATION PARAMETERS OF THE PRIMARY CONFIGURATION.**

| Parameter | Value |
|---|---|
| Carrier frequency | 7.125 GHz (FR3) |
| Subcarrier spacing | 30 kHz (numerology $\mu = 1$) |
| Allocation | 51 PRBs (612 subcarriers) |
| Slot | 14 OFDM symbols (nominal 0.5 ms slot; 0.467 ms simulated without cyclic prefix); frequency-domain channel without cyclic prefix (Section II-D) |
| Channel application | Per-subcarrier multiply in the frequency domain, no cyclic prefix; phase noise and IQ imbalance applied to the time-domain samples of each symbol; noise added before the receive-side impairments |
| PDSCH / DMRS | Mapping type A, front-loaded DMRS, one additional DMRS position; pilots on all 12 subcarriers of each DMRS symbol (full-symbol grid with random QPSK values, not the type-1 comb) |
| MCS | 27 (256-QAM, code rate 948/1024) |
| Channel coding | 3GPP LDPC per TS 38.212 |
| LDPC decoding | Min-sum belief propagation, fixed 25 iterations; block errors counted by comparing decoded and transmitted bits (CRC results not used) |
| Antenna configuration | SIMO 1×2 (primary) |
| UE speed | 3 km/h |
| Channel model (training / nominal) | CDL-C, 100 ns delay spread |
| Channel-shift evaluation | CDL-D, CDL-E at the training impairment level |
| Phase noise | TR 38.803 pole–zero model [51, Table 6.1.10-1], $PSD_0$ = 15 dB at the 29.55 GHz reference, scaled to 7.125 GHz; UE +3 dB |
| IQ imbalance | Target IRR 25 dB; per-antenna IRR ~ N(25 dB, 2 dB) in dB, drawn once with a fixed seed, clamped [5, 60] dB; ≈7.8% gain, 4.5° phase at the target |
| Impairment-shift evaluation | Target IRR 20 dB and 35 dB, same per-antenna draw |
| Training data | Generated on the fly; one million codewords; target IRR fixed at 25 dB |
| Training SNR distribution | Per step, the mean of 32 draws from N(22 dB, 3 dB) clipped to [16, 28] dB; realized mean 22.0 dB, standard deviation 0.51 dB, range 20.0–24.1 dB |
| Optimizer / loss | Adam, initial learning rate $10^{-3}$ (constant during imitation, cosine decay to $10^{-5}$ over the focal phase), gradient-norm clip 5.0; focal binary cross-entropy ($\gamma = 2$) with 10% imitation pretraining |
| $\Delta_{\max}$ sweep | {ln 2, ln 4, ln 8, ln 16, ∞} nats, inference-only |
| Seeds / Monte-Carlo | Seeds 42/43/44; two runs of 960 TTIs per SNR point per seed |
| Evaluation Eb/N0 grid | 16–24 dB, 1 dB step |
| BLER target | 10% operating point, log-linear interpolation |
| Software | Sionna 1.2.2, TensorFlow 2.16.2 |

## *B. In-Distribution Results at the Fair Baseline*

Fig. 3 summarizes the attribution chain at the primary operating point under combined phase noise and IQ imbalance. The uncompensated classical receiver (L1) cannot reach the 10% BLER target: its minimum over the evaluated SNR range, reached at the top of the sweep, is ≈0.82, because the IQ-imbalance image term at 25 dB IRR is comparable to the 256-QAM decision-region width and the LDPC decoder fails systematically. Classical compensation alone repairs this entirely: L2-real reaches 10% BLER at 20.49 dB Eb/N0, indistinguishable from L2-genie: DMRS-based estimation of the imbalance parameters costs nothing measurable. Against this fair baseline, the unconstrained neural receiver R3 reaches 19.05 dB, a gain of 1.44 dB; at this operating point bounded R5 moves between the two endpoints as $\Delta_{\max}$ grows (Section VII-D). That ordering does not hold at every condition, and Section VII-C reports where it does not. The attribution is specific: the neural gain is not IQ-imbalance compensation – the classical inverse already compensates it to within the measurement resolution – but end-to-end joint estimation, equalization, and demapping under the residual impairments.

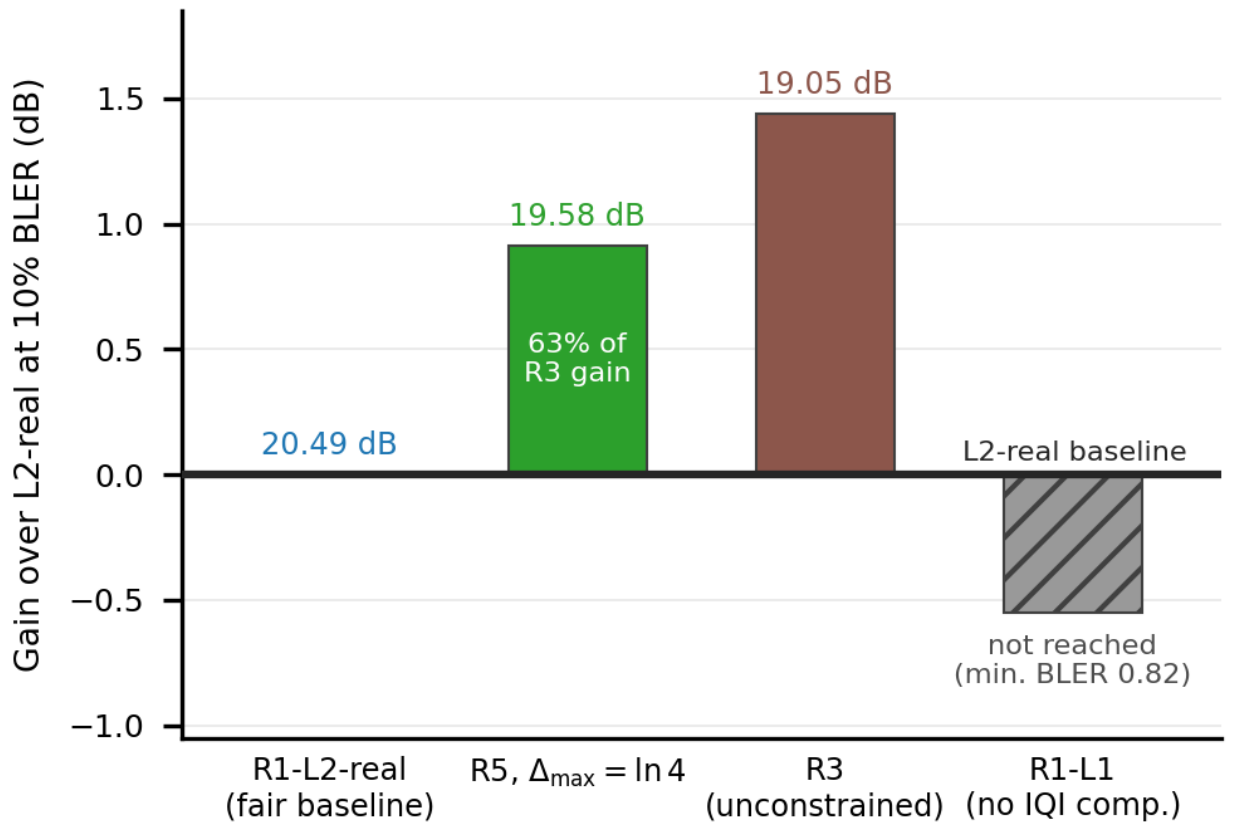

**Fig. 3. Attribution of receiver performance under combined phase noise and IQ imbalance (CDL-C, IRR = 25 dB). R1-L1 (no IQ-imbalance compensation) does not reach the 10% BLER target at any swept SNR, with a minimum over the evaluated range of ≈0.82 at the top of the sweep; classical L2-real reaches 20.49 dB; trained R3 reaches 19.05 dB; bounded R5 at $\Delta_{\max}$ = ln 4 recovers 63% of the R3 gain.**

At rank-2 the classical baseline is evaluated in two forms: an oracle bound with genie IQ-imbalance (IQI) knowledge (L2-genie, a labeled diagnostic) and the implementable receiver with DMRS-estimated compensation (L2-real), which carries every comparison (Table IV-a). The headline comparison of L2-real against L2-genie is common-random-numbers (CRN) paired (identical seed, grid and counts) under the three-seed protocol of Section V-E, on a fine grid with counts raised until each arm's crossing standard error is below 0.05 dB; the quoted difference carries the cross-seed spread. L2-genie reaches the 10% target at 0.91 dB per-stream SNR and L2-real at 1.12 dB (three-seed means): estimating the imbalance from DMRS costs 0.21 dB at rank-2 (cross-seed standard deviation 0.01; per-seed Monte-Carlo standard error of the difference about 0.05 dB); above 10 dB the DMRS-estimated arm keeps a small residual, a block-error rate pooled over three seeds of $1.5 \times 10^{-3}$ against $5.7 \times 10^{-4}$ for L2-genie (63,360 blocks per arm; the difference exceeds twice its standard error). The rank-2 conclusion therefore stands on an implementable baseline: in the evaluated configuration the classical compensation already captures the impairment structure, and the evaluated DeepRx-style neural receiver does not match it (training ladder shown for reference in Table IV-b, measured on one seed). In that ladder LMMSE ≈ MRC, which indicates that the input transform is not the limiting factor for this architecture. We limit this claim to the evaluated architecture and rank-2 configuration. It does not establish that neural MIMO receivers in general have no remaining headroom, or that the classical solution is near-optimal beyond this configuration; scaling neural MIMO receivers to higher spatial orders is an active line [66].

**TABLE IV-a**
**RANK-2 MIMO CLASSICAL COMPARISON AT MCS 27 (256 TRANSMIT ELEMENTS TO 2 RECEIVE CHAINS, CDL-C, 51 PRB, PHASE NOISE + IQI AT IRR = 25 dB).**

| Receiver | 10% BLER (per-stream SNR) | BLER above 10 dB | Grid |
| --- | --- | --- | --- |
| Classical, impairments OFF | 1.00 dB | $5.2 \times 10^{-4}$ | coarse |
| Classical L1 (no IQI comp) | unreachable | 1.000 | coarse |
| Classical L2-genie (oracle bound, diagnostic) | 0.91 (0.03) | $5.7 \times 10^{-4}$ | fine |
| Classical L2-real (DMRS-estimated, the baseline) | 1.12 (0.02) | $1.5 \times 10^{-3}$ | fine |

(a) The precoder is a wideband SVD-genie surrogate.
(b) L2-real is the baseline; L2-genie is a labeled oracle diagnostic.
(c) Grids differ and are labeled per row: the coarse rows run −4 to 20 dB at 1920 blocks per point (crossing standard error 0.11 dB); the fine rows use a fine grid at 17,280 blocks per point on each of three seeds (seeds 42/43/44; per-seed crossing standard error 0.032–0.044 dB), quoted as the three-seed mean with the cross-seed standard deviation.
(d) Coarse and fine values are not commensurable – the coarse-grid genie reference is 0.99 dB.
(e) BLER above 10 dB: the L2 rows give the block-error rate pooled over the full-grid points at or above 10 dB per-stream SNR and over three seeds (63,360 blocks per arm); the impairments-OFF entry is one block error in the 1,920 blocks of the 20 dB grid point, the per-point resolution rather than a measured floor, and the L1 entry is 1.000 at every point (both seed 42, not re-run).

**TABLE IV-b**
**RANK-2 NEURAL TRAINING LADDER AT THE SAME CONFIGURATION.**

| Neural variant | 10% BLER | Minimum BLER over the swept range | Final focal loss |
| --- | --- | --- | --- |
| Neural, plain convolution | unreachable | ≈43% | 0.0096 |
| Neural, MRC input transform | unreachable | ≈30% | 0.0079 |
| Neural, LMMSE input transform | unreachable | ≈28% | 0.0034 |

(a) Measured on one seed (two Monte-Carlo runs per point, coarse grid) and shown for reference only; not comparable with Table IV-a.
(b) All three neural input-transformation variants converge in training yet do not reach the 10% target at evaluation.

## *C. Two-Axis Out-of-Distribution Evaluation*

Robustness is evaluated along two axes together and on one condition that combines them (Table V, Fig. 4): channel shift, training on CDL-C, testing on CDL-D and CDL-E at the training impairment level, and impairment shift, testing on CDL-C with the IQ-imbalance level moved from the training value of 25 dB IRR to 20 dB and 35 dB. The two axes answer differently, and reporting only one of them would misstate the safety story.

On the channel axis, R3 does not regress: CDL-D and CDL-E are LOS-dominant and mechanically easier than the NLOS training channel, and every receiver improves by roughly 1.7–1.9 dB; the bound costs a few tenths of a decibel of that gain at small $\Delta_{\max}$. On the impairment axis, the unconstrained R3, trained at a fixed 25 dB IRR, regresses catastrophically: at 20 dB IRR it cannot reach 10% BLER at any swept SNR on any of the three seeds (its minimum over the evaluated SNR range is 0.36, standard deviation (SD) 0.01, still decreasing at the top of the sweep), and at 35 dB IRR it lands 1.72 dB worse than the classical baseline despite the milder impairment. Bounded R5 holds on both axes; on the impairment axis the best bounded setting outperforms both of its own endpoints at both conditions. At 20 dB IRR, $\Delta_{\max} = \ln 4$ reaches 20.19 dB against 20.54 dB for the classical baseline, with the unconstrained receiver not reaching the target at any swept SNR; at 35 dB IRR, $\Delta_{\max} = \ln 4$ reaches 19.79 dB and $\Delta_{\max} = \ln 8$ and $\ln 16$ both reach 19.70 dB, 0.76–0.77 dB better than the classical baseline and 2.48–2.49 dB better than the unconstrained receiver. This is a measured block-error result and not a consequence of Theorem 1, which bounds the per-bit LLR deviation and not the decoded outcome. The clip diagnostics below show the mechanism: wherever the classical magnitude exceeds $\Delta_{\max}$ the clip keeps the classical sign, which repairs the wrong decisions the shifted network produces. The same interior optimum appears independently in the convex-interpolation sweep of Section VII-E, where a fixed mixing weight below one outperforms the pure neural stream. Under the 300 ns stability check the same ordering appears weakly, with $\Delta_{\max} = \ln 16$ reaching 18.98 dB against 19.04 dB unbounded; at 0.06 dB across three seeds the sign is not resolved and we do not attribute a mechanism to it. The same stability appears on both fresh models of Table VI (19.30 against 19.36 dB and 19.03 against 19.01 dB unbounded). Fig. 5 shows the underlying BLER curves.

A further condition combines the two axes: CDL-D at 20 dB IRR, the primary channel-shift condition at the impairment level where the bound matters, so that the two shifts are evaluated together as well as separately (Table V). The impairment shift dominates. The unconstrained receiver does not reach 10% BLER at any swept SNR on any of the three seeds, as on CDL-C at the same IRR; its minimum over the evaluated range, 0.165 (cross-seed standard deviation 0.011) at the top of the sweep, against 0.363 (cross-seed standard deviation 0.008) there, shows that the easier channel helps it but does not rescue it. The classical baseline reaches 18.65 dB, 0.03 dB above its CDL-D value at the training impairment level, and the bounded receiver at $\Delta_{\max} = \ln 4$ reaches 18.18 dB, 0.47 dB below the classical baseline, with an interior optimum shared by $\Delta_{\max} = \ln 4$ and $\ln 8$ (18.18 and 18.16 dB, indistinguishable at three seeds) and $\Delta_{\max} = \ln 2$ and $\ln 16$ above them. On this one joint condition the two shifts therefore do not interact adversely: the bound's behavior is that of the impairment axis, carried over to the shifted channel. One combined condition does not establish behavior under arbitrary combinations, and we claim no more.

The framing of this finding matters: the R3 evaluated here was deliberately trained at a fixed impairment level, so its failure is that of a fixed-distribution model outside its training support, a controllable proxy for unanticipated-condition failure, not a general claim that neural receivers are brittle to IQ-imbalance variation. A practitioner anticipating IRR variation would randomize it during training, and we test that remedy directly with the matched pair of Section V-B: R3", trained at the fixed 25 dB target value, and G', trained with the ratio redrawn per batch from [20, 40] dB, identical in every other setting. Both are fresh training runs under fully recorded configurations. R3" is not a reconstruction of R3 – its values differ from those of R3 in Table V by about 0.3 dB, in both directions – so the pair is compared only with itself, and Table VI reports it on all six of its conditions with the bounded arm at $\Delta_{\max} = \ln 4$. Between-training-run variability was not quantified for this pair, so the conclusion drawn from it is conditional on this one matched pair; for the LMMSE-fed receiver of Section VII-F, three training runs span 0.27 dB in distribution and the same outcome (no crossing on any run) at 20 dB IRR, which gives the scale of that variability for one receiver of this family; it is comparable to the 0.35 dB in-distribution difference between the two models of the pair reported below, and smaller than the others.

Randomizing the training impairment helps the unconstrained receiver where it already worked, by 0.35 dB in distribution and 1.18 dB at 35 dB IRR, but does not rescue the condition that motivates the bound: at 20 dB IRR neither model reaches 10% BLER at any swept SNR, the minimum over the evaluated SNR range falling only from 0.39 to 0.35. It also costs on the axis it was not aimed at, worsening the unconstrained receiver by 0.46 dB on CDL-D and 0.53 dB on CDL-E. Randomized training moves the receiver's weakness rather than removing it. The bound behaves the same way on both models: at $\Delta_{\max} = \ln 4$ it improves on the classical baseline on all six conditions of Table VI for G', by 0.28 to 0.76 dB. The per-bit deviation cap holds by construction rather than by coverage of the training distribution; the block-error improvement is measured. This is the bound's value: the unanticipated long tail, conditions the operator did not know to simulate, where the per-bit LLR-deviation certificate caps the deviation from the classical baseline regardless of which axis caused the shift, while still extracting bound-limited gain from the network. As with Table V, this is a measured block-error result; Theorem 1 certifies the per-bit deviation, not the outcome.

**TABLE V**
**MEASURED 10% BLER OPERATING POINT (Eb/N0, dB) ACROSS THE TWO-AXIS OUT-OF-DISTRIBUTION EVALUATION.**

| Condition | $\Delta_{max} = 0$ (L2) | ln 2 | ln 4 | ln 8 | ln 16 | $\infty$ (R3) |
| --- | --- | --- | --- | --- | --- | --- |
| CDL-C, IRR = 25 (in-distribution) | 20.49 (0.06) | 19.96 (0.04) | 19.58 (0.03) | 19.25 (0.02) | 19.06 (0.05) | 19.05 (0.06) |
| CDL-D, IRR = 25 (channel shift) | 18.62 (0.03) | 18.28 (0.04) | 17.88 (0.03) | 17.48 (0.02) | 17.30 (0.03) | 17.24 (0.00) |
| CDL-E, IRR = 25 (channel shift) | 18.62 (0.04) | 18.25 (0.01) | 17.82 (0.02) | 17.48 (0.04) | 17.27 (0.04) | 17.22 (0.01) |
| CDL-C, IRR = 20 (5 dB more severe) | 20.54 (0.06) | 20.30 (0.04) | 20.19 (0.03) | 20.34 (0.01) | 20.57 (0.06) | not reached* |
| CDL-C, IRR = 35 (10 dB milder) | 20.46 (0.06) | 20.03 (0.04) | 19.79 (0.07) | 19.70 (0.05) | 19.70 (0.05) | 22.18 (0.05) |
| CDL-D, IRR = 20 (channel and impairment shift together) | 18.65 (0.03) | 18.35 (0.05) | 18.18 (0.02) | 18.16 (0.02) | 18.25 (0.03) | not reached** |
| CDL-C, 300 ns delay spread (in-model stability check, not a shift axis – frequency-domain channel, no cyclic prefix) | 20.48 (0.10) | 19.92 (0.05) | 19.54 (0.05) | 19.21 (0.03) | 18.98 (0.05) | 19.04 (0.00) |

(a) Columns sweep the bound from $\Delta_{\max} = 0$ (= L2-real) to $\infty$ (= R3).

(b) Values are three-seed means with the cross-seed standard deviation in parentheses (seeds 42/43/44, 960 TTI × two Monte-Carlo runs per point).

(c) The quoted spread is the cross-seed standard deviation of the crossing, not a Monte-Carlo confidence interval on BLER; it does not vary the IQ-imbalance realization (Section V-E).

*At IRR = 20 dB the unconstrained receiver does not reach 10% BLER at any swept SNR on any of the three seeds; its minimum over the evaluated SNR range is 0.36 (SD 0.01), still decreasing at the top of the sweep.

**At IRR = 20 dB on CDL-D the unconstrained receiver does not reach 10% BLER at any swept SNR on any of the three seeds; its minimum over the evaluated SNR range is 0.16 (SD 0.01), at the top of the sweep on every seed.

**TABLE VI**
**MATCHED-PAIR SIDE EXPERIMENT: 10% BLER EB/N0 (dB) FOR A FIXED-IRR AND A RANDOMIZED-IRR TRAINING SPECIFICATION.**

| Condition | L2-real | R3'' ln 4 | R3'' unbounded | G' ln 4 | G' unbounded |
| --- | --- | --- | --- | --- | --- |
| CDL-C, IRR 25 dB (in-distribution) | 20.49 (0.06) | 19.62 (0.03) | 19.36 (0.06) | 19.77 (0.02) | 19.01 (0.08) |
| CDL-C, IRR 20 dB | 20.54 (0.06) | 20.15 (0.07) | not reached* | 20.26 (0.02) | not reached* |
| CDL-C, IRR 35 dB | 20.46 (0.06) | 19.85 (0.07) | 22.45 (0.05) | 19.90 (0.06) | 21.27 (0.06) |
| CDL-D | 18.62 (0.03) | 17.80 (0.03) | 17.01 (0.00) | 18.02 (0.01) | 17.47 (0.01) |
| CDL-E | 18.62 (0.04) | 17.76 (0.00) | 16.96 (0.02) | 18.02 (0.01) | 17.49 (0.02) |
| CDL-C, 300 ns delay spread<br>(in-model stability check, not a shift axis – frequency-domain channel, no cyclic prefix) | 20.48 (0.10) | 19.57 (0.05) | 19.30 (0.04) | 19.72 (0.05) | 19.03 (0.01) |

(a) Three-seed mean with the cross-seed standard deviation in parentheses (seeds 42/43/44, 960 TTI × two Monte-Carlo runs per point).
(b) R3'' trained at a fixed target IRR of 25 dB; G' with the target IRR redrawn per batch from a uniform distribution on [20, 40] dB; identical otherwise.
(c) Both are fresh training runs under fully recorded configurations and are not comparable with Table V (see text).
(d) Bounded arm shown at $\Delta_{max}$ = ln 4.
*Does not reach 10% BLER at any swept SNR; minimum over the evaluated SNR range 0.39 (R3'') and 0.35 (G'), at the grid edge.

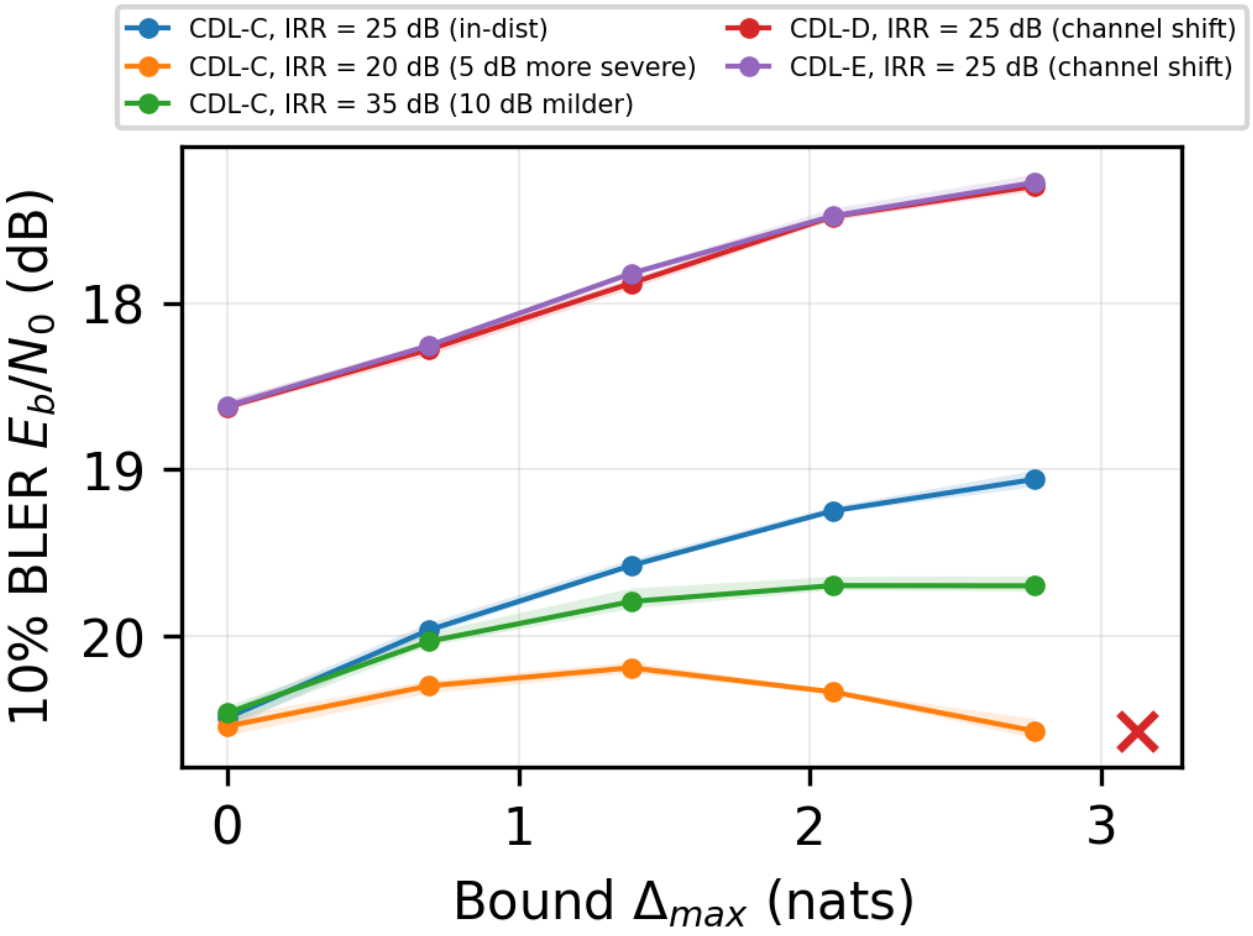

**Fig. 4. Two-axis out-of-distribution evaluation of R5: 10% BLER operating point versus $\Delta_{max}$ for the in-distribution condition and the four single-axis shift conditions of Table V (the joint condition and the 300 ns stability check are tabulated only). Channel shift (CDL-D, CDL-E): R3 generalizes positively and the bound costs gain. Impairment shift (IRR ≠ 25 dB): R3 regresses and the bound protects, outperforming both endpoints. The × marks R3 unreachable at IRR = 20 dB. Shaded band spans the three-seed min-max.**

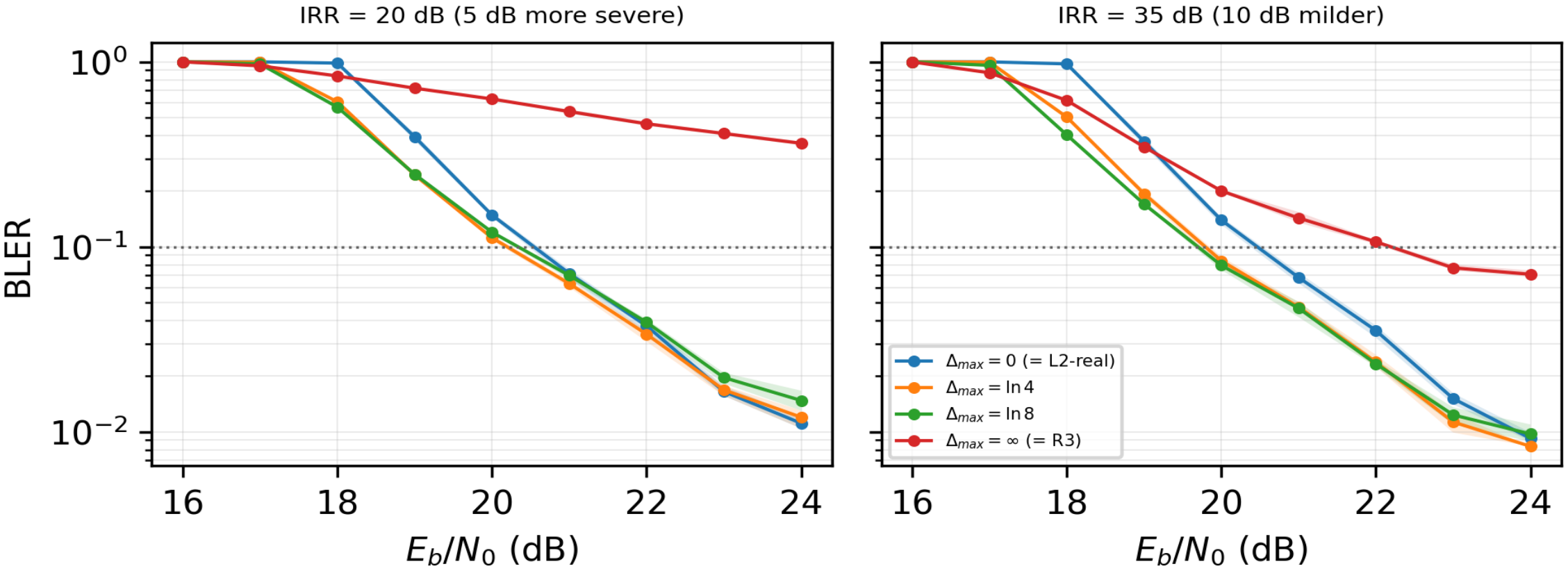

**Fig. 5. R3 trained at IRR = 25 dB and evaluated at IRR = 20 dB (left, more severe than training) and IRR = 35 dB (right, milder than training). The unconstrained R3 plateaus above 10% BLER at IRR = 20 dB and crosses only at 22.18 dB, 1.72 dB above the classical baseline, at IRR = 35 dB while classical L2-real and bounded R5 reach the waterfall cleanly; R5 at $\Delta_{max}$ = ln 8 outperforms both endpoints at IRR = 35 dB. Shaded band spans the three-seed min-max.**

Why does the bounded receiver outperform both of its endpoints under shift, and what does the clip do to the neural output? The clip diagnostics (paired on the shared LLR dumps of the three evaluation seeds and pooled over the 16-24 dB sweep unless a point is named; three-seed means, whose cross-seed spread lies below the printed precision, with the finer breakdowns on seed 42) answer both. The bound is not a rare-event guard: at $\Delta_{max} = \ln 4$ the projection alters 92.8% of all bit LLRs in distribution (80.0% at 16 dB, 99.8% at 24 dB), and even at ln 16 the fraction is 86.7% (seed 42); the median absolute neural-classical LLR difference is 25.3 against a ladder whose largest bound is $\ln 16 \approx 2.77$. That difference is large because the two receivers operate on different scales, not because the neural correction is large: the classical max-log LLRs are the larger ones by far, with a median magnitude ratio $|L_{R3}|/|L_c|$ of 0.24 (0.87 at the 90th percentile; seed 42), so on most bits the clip binds because the classical magnitude exceeds $\Delta_{max}$, and the bounded output there is the classical LLR moved by at most $\Delta_{max}$ toward the neural value. What passes through is the neural receiver's hard decision where the classical receiver is unsure. Over all bits in distribution the neural hard-decision error rate is 0.51% against 0.73% for the classical chain, and the bounded output's is 0.51%: the clip inherits almost the whole of the neural improvement in decisions. Of the bits on which the two receivers disagree in sign (seed 42), 58% lie where $|L_c| \leq \Delta_{max}$ and the envelope $[L_c - \Delta_{max}, L_c + \Delta_{max}]$ still contains the neural sign; on the other 42% the classical magnitude exceeds $\Delta_{max}$, the clip keeps the classical sign (Theorem 1), and in distribution that arbitration is neutral: it repairs about 1.67 million wrong neural decisions and reverses about 1.71 million correct ones per seed (ratio 0.97-0.98). Calibration tells the same story from the other side: binned by stated magnitude, the classical LLRs are close to calibrated (empirical log-odds of a correct decision 1.03 times the stated value), the neural LLRs are under-confident by a factor of 1.73, and the bounded output sits at 1.25. The clip therefore does not trim over-confident neural magnitudes; it carries the neural decisions onto the classical reliability scale. The gap that remains between the bounded and unconstrained receivers in distribution (19.58 against 19.05 dB) is, on this reading, the reliability information in the neural magnitudes that the clip replaces by the classical ones; we state it as the reading the statistics support, not as a decoder-level result. Under impairment shift the picture inverts. At 20 dB IRR the neural hard-decision error rate rises to 1.36% over all bits, above the classical 0.74%, and at the top of the sweep it is twelve times the classical rate (0.73% against 0.06% at 24 dB); among clipped bits the neural sign is wrong on 1.20%, against 0.32% in distribution and 0.74% at 35 dB IRR, while the classical anchor's share barely moves with the shift, 0.55-0.56% on the three CDL-C conditions and 0.43-0.44% on CDL-D and CDL-E. The same arbitration that was neutral in distribution is now protective: where the two receivers disagree and the classical magnitude exceeds $\Delta_{max}$, the clip repairs 5.8 wrong neural decisions for every correct one it reverses (2.8 at 35 dB IRR; about one on CDL-D and CDL-E, where the unconstrained receiver does not regress), and the bounded output's error rate, 0.66%, falls below both endpoints. This accounts for the two-sided behavior in Table V: under nominal conditions the bound passes the neural receiver's decisions through on the bits that decide the block and costs the reliability information in its magnitudes; under shift the classical anchor arbitrates the growing share of wrong neural decisions, and the bounded receiver outperforms both endpoints.

## *D. R5 $\Delta_{max}$ Sweep: The Gain-versus-Safety Frontier*

Fig. 6 traces the headline result: the 10% BLER operating point as a function of $\Delta_{max}$ on CDL-C at IRR 25. The frontier is concave: $\Delta_{max} = \ln 4$, a factor-of-four cap on the posterior odds of any single bit, already captures 63% of the unconstrained gain (19.58 dB on the span from 20.49 to 19.05 dB); ln8 captures 86% (19.25 dB); and ln16 captures 99% (19.06 dB), statistically indistinguishable from unbounded R3. Fig. 7 shows the underlying BLER-versus-SNR curves: at this nominal condition the bounded family interpolates between the classical and unconstrained endpoints across the whole waterfall, consistent with, though not formally implied by, the per-LLR envelope of Theorem 1. The ordering is a property of this condition rather than of the construction; Section VII-C reports conditions on which intermediate settings fall below both endpoints. The defensible operating point is $\Delta_{max} = \ln 4$: the majority of the gain at a tight LLR-deviation envelope; values beyond ln 16 buy nothing measurable.

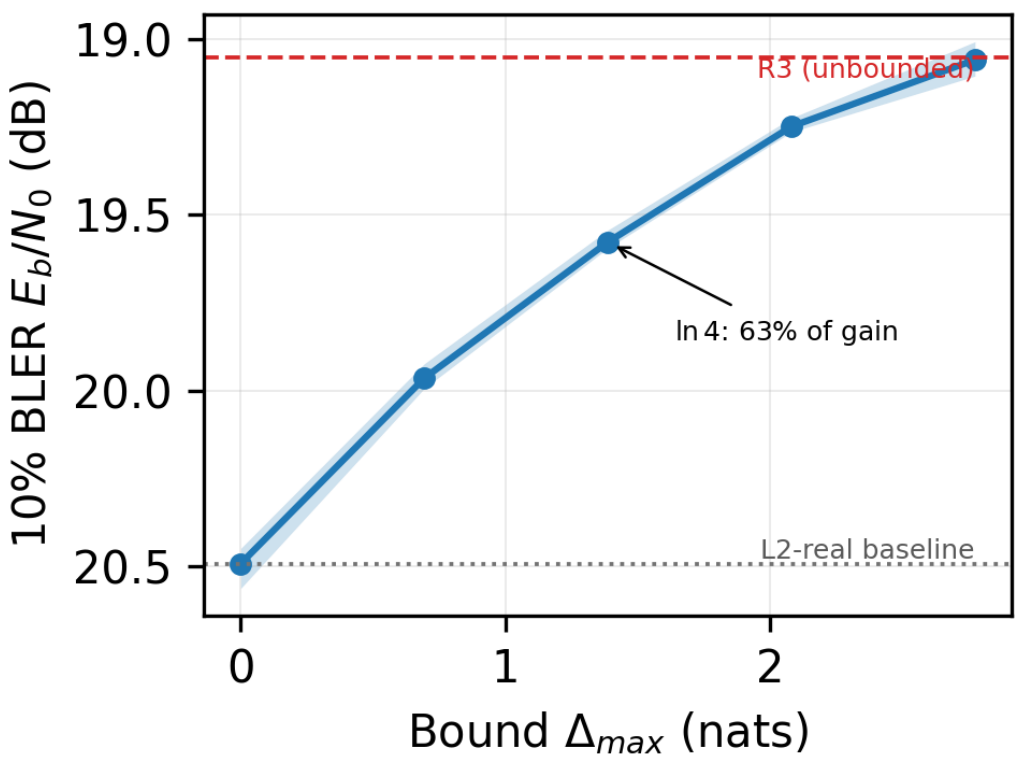

**Fig. 6. Bounded R5 gain-versus-safety frontier (CDL-C, IRR = 25 dB). $\Delta_{max} = 0$ recovers the classical L2-real baseline exactly (Theorem 1) and $\Delta_{max} \rightarrow \infty$ recovers R3 exactly. The frontier is concave: ln 4 captures 63% of the unconstrained gain and ln 16 captures 99%. Shaded band spans the three-seed min-max.**

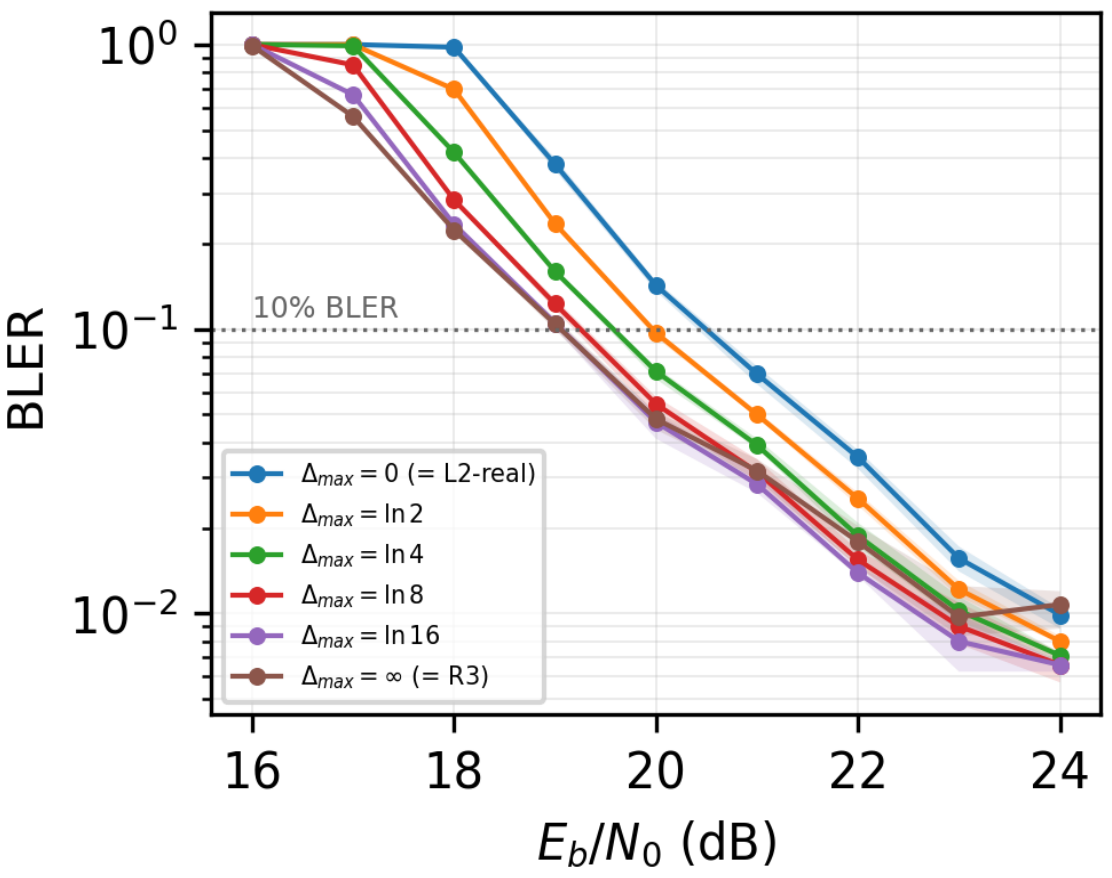

**Fig. 7. BLER versus Eb/N0 at MCS 27 (CDL-C, IRR = 25 dB) for the six bound values of Fig. 6. The bounded family interpolates between L2-real ($\Delta_{max} = 0$) and R3 ($\Delta_{max} \to \infty$). Shaded band spans the three-seed min-max.**

### *E. Comparison against Generic Classical–Neural Fusion*

To determine what the bounded receiver provides beyond simpler combinations of the same two LLR streams, we evaluated four generic fusion rules offline on the identical LLR dumps used throughout: convex interpolation, confidence-based selection, block-level gating, and a plain fixed-range clip that is not anchored to the classical estimate; learned counterparts exist for both the refinement [24] and the selection [67] operations. Each swept parameter reproduces its endpoints exactly, at maximum absolute LLR difference zero at floating-point precision across 105 endpoint checks over three seeds, which is what makes the interior of each sweep trustworthy.

Three of the four add nothing: confidence selection, block gating and the unanchored clip all optimize to one endpoint or the other, or to within 0.01 dB of one. Convex interpolation does not. It is non-monotonic in $\lambda$, with an interior minimum that beats both endpoints, which is the variance-reduction gain expected from averaging two estimates whose errors are partly independent.

That interior minimum outperforms the bounded receiver on all five conditions of the fusion comparison. At the nominal condition, convex interpolation at $\lambda = 0.75$ reaches 18.65 dB (three-seed mean, SD 0.08) against 19.58 dB (SD 0.03) for the bound at $\Delta_{max} = \ln 4$, a margin of 0.93 dB. Taking the best $\lambda$ per condition, the margin over the bound ranges from 0.27 to 1.16 dB. The bounded receiver does not achieve the lowest measured block-error rate under these evaluated conditions.

The comparison that matters operationally is between settings a deployed receiver could actually hold fixed, since selecting $\lambda$ per condition presumes knowledge of the condition. Two fixed interpolation weights and the bound, against the classical baseline (Table VII):

**TABLE VII**
**FIXED SETTINGS A DEPLOYED RECEIVER COULD HOLD ACROSS ALL FIVE EVALUATED CONDITIONS: 10% BLER CROSSING IN Eb/N0 (dB), LOWER IS BETTER.**

| Condition | L2-real | R5 $\Delta_{max} = \ln 4$ | Convex interpolation, $\lambda = 0.5$ | Convex interpolation, $\lambda = 0.75$ |
| --- | --- | --- | --- | --- |
| CDL-C, IRR 25 dB (nominal) | 20.49 (0.06) | 19.58 (0.03) | 19.06 (0.06) | 18.65 (0.08) |
| CDL-C, IRR 20 dB | 20.54 (0.06) | 20.19 (0.03) | 19.92 (0.05) | 20.89 (0.06) |
| CDL-C, IRR 35 dB | 20.46 (0.06) | 19.79 (0.07) | 19.30 (0.04) | 19.42 (0.05) |
| CDL-D | 18.62 (0.03) | 17.88 (0.03) | 17.19 (0.04) | 16.73 (0.03) |
| CDL-E | 18.62 (0.04) | 17.82 (0.02) | 17.17 (0.01) | 16.66 (0.01) |

(a) Three-seed mean with the cross-seed standard deviation in parentheses (seeds 42/43/44); every arm is computed offline on the LLR dumps of the same realizations, so comparisons within a row are paired.

Two facts are visible at once. The weight that is best nominally, $\lambda = 0.75$, regresses under impairment shift: at IRR 20 dB it reaches 20.89 dB, 0.35 dB worse than the classical baseline it was meant to improve on (SD 0.03), and interpolation collapses to no reachable crossing at $\lambda = 1$. But $\lambda = 0.5$ does not regress. It is better than the classical baseline on all five conditions, by 0.62 to 1.45 dB, and better than the bound on all five, by 0.27 to 0.69 dB.

The regression and the margins are three-seed measurements: the fusion sweeps were computed offline on LLR dumps written for all three seeds, and the quoted spread is the cross-seed standard deviation of the paired crossing. Fig. 8 plots the same comparison as gain over the classical baseline; the one bar below zero is the nominally optimal weight at 20 dB IRR.

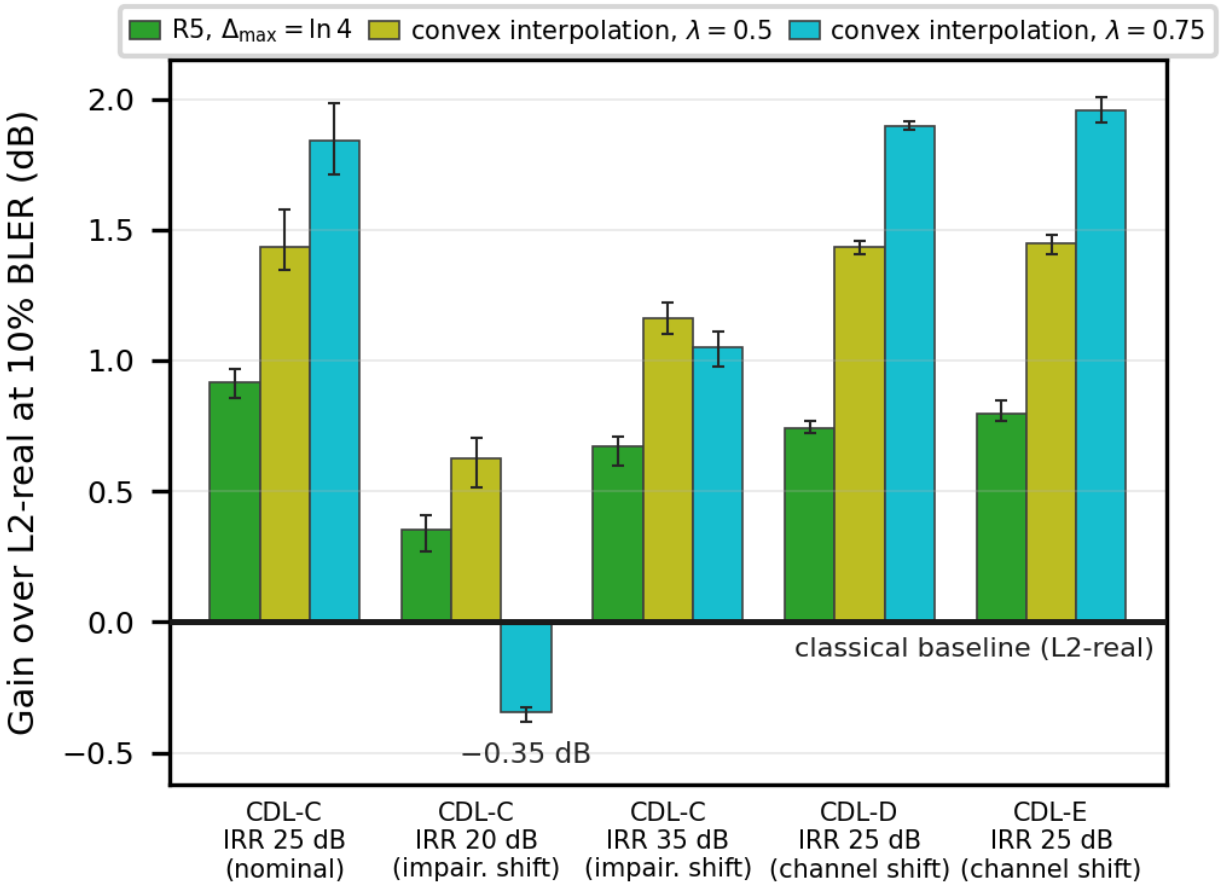

**Fig. 8. Fusion rules against the bound, as gain over the classical baseline at 10% BLER (three-seed mean, paired on shared realizations per seed; whiskers span the three-seed min-max). Above the zero line is better than L2-real. The fixed weight $\lambda = 0.75$, optimal at the nominal condition, falls below the baseline at 20 dB IRR; the bounded receiver at $\Delta_{max} = \ln 4$ does not fall below it on any condition. Absolute values in Table VII.**

What distinguishes the bounded receiver is therefore not its error rate but the modality of its claim. That $\lambda = 0.5$ is never worse than the classical baseline is an observation over five conditions and three seeds. It carries no certificate, and our own sweep shows the ordering among interpolation weights is condition-dependent, since $\lambda = 0.75$ wins nominally and loses at IRR 20 dB. Nothing in the construction of convex interpolation prevents an unevaluated condition from reversing $\lambda = 0.5$ in the same way. By contrast, the per-bit deviation bound of Theorem 1 holds by construction on every condition, including conditions never evaluated, and at $\Delta_{max} = 0$ the receiver reduces exactly to the classical baseline. Convex interpolation likewise recovers the classical receiver only at $\lambda = 0$, where the neural contribution is identically zero; the difference is that at every nonzero weight its per-bit deviation from the classical LLRs is unbounded, whereas R5's is capped at $\Delta_{max}$.

The stress test of Section IV-B makes the distinction concrete. Under the bound, the broken second receiver's per-bit deviation from the classical LLRs is capped at $\Delta_{max}$ regardless of how far its own LLRs have drifted, which is what allows the clip to recover it; a convex combination at any fixed weight $\lambda > 0$ has no such cap, since it passes a fraction $\lambda$ of every excursion through to the decoder unbounded. We did not measure the fusion rules on the broken receiver; the statement is a property of the two constructions, not a measured comparison.

Computational cost does not distinguish the two approaches, since convex interpolation requires both LLR streams, as does the bounded receiver.

Accordingly, the distinguishing property of R5 among the evaluated combination rules is that its nonzero settings enforce a pre-specified finite per-bit deviation cap; every rule, R5 included, has a zero-contribution classical endpoint. Where the objective is the lowest measured block error rate under conditions known in advance, convex interpolation is the better choice on this evidence.

## *F. Classical Front Ends: LS, Practical-Prior LMMSE and Oracle-Prior LMMSE*

Table VIII places the three classical front ends of Section III side by side on the five single-axis conditions and the joint condition, with the LS-fed unconstrained neural receiver for reference and, on two conditions, the same architecture retrained on the practical-prior LMMSE estimate. The oracle-prior column is a diagnostic ceiling and the practical-prior column is an implementable chain; they differ only in the prior, as specified in Section III. In distribution the practical-prior chain reaches 17.07 dB, 0.13 dB behind the oracle diagnostic and 3.43 dB ahead of the LS chain, so a prior fitted from pilots alone recovers almost the whole estimator headroom; it is 2.0 dB ahead of the LS-fed unconstrained neural receiver. Under impairment shift it is as insensitive as the oracle, 17.10 and 17.07 dB at 20 and 35 dB IRR, where the channel model and hence the prior are unchanged. Under channel shift the fixed prior fails outright, exactly as the oracle does on CDL-D and CDL-E: on CDL-D, CDL-E and the joint condition the practical chain reaches no 10% crossing at any swept SNR (minimum BLER 0.88–0.90, 0.97 and 0.88–0.90, at interior points of the sweep), while the LS chain crosses at 18.62–18.65 dB on all three and the LS-fed neural receiver at 17.24 and 17.22 dB on CDL-D and CDL-E.

The last column of Table VIII measures what the stronger front end does to the neural receiver itself. Retrained on the practical-prior LMMSE estimate instead of LS, with every other setting of R3" (Table VI) unchanged, the unconstrained receiver reaches 18.81 dB in distribution (three training runs, each evaluated on three seeds; SD across runs 0.14) against 17.07 dB for the practical-prior classical chain, 1.75 dB behind it with the same channel estimator; at 20 dB IRR it does not reach 10% BLER at any swept SNR on any run or seed (minimum BLER 0.13–0.16 at the top of the sweep), while the classical chain crosses at 17.10 dB. The stronger estimator therefore moves the two receivers by different amounts, in distribution by 3.43 dB for the classical chain and by 0.54 dB for the neural receiver against its configuration-matched LS-fed twin R3" (one training run, against the three runs of the LMMSE-fed receiver, which span 0.27 dB in distribution). Two conclusions are drawn and no more. First, the neural gain reported throughout this paper is a gain over the deployed LS chain; against a classical chain with a practical pilot-fitted prior the ordering in distribution is reversed, the practical-prior classical chain (17.07 dB) ahead of the unconstrained neural receiver (19.05 dB), which is ahead of the LS chain (20.49 dB): the headline gain is specific to the LS baseline and does not extend to the stronger practical-prior classical estimator. Second, a fixed prior is a fixed assumption: on the channel axis the practical prior fails outright, exactly as the oracle prior does, which is the same failure mode, at the estimator level, that the bound of Theorem 1 is built to contain at the LLR level; the LS chain, which assumes nothing, crosses on every condition.

**TABLE VIII**
**CLASSICAL FRONT ENDS AT THE 10% BLER OPERATING POINT (Eb/N0, dB): THE LS CHAIN, THE PRACTICAL-PRIOR LMMSE CHAIN AND THE ORACLE-PRIOR LMMSE DIAGNOSTIC, WITH THE UNCONSTRAINED NEURAL RECEIVER FED BY THE LS ESTIMATE AND, ON TWO CONDITIONS, BY THE PRACTICAL-PRIOR LMMSE ESTIMATE.**

| Condition | L2-real (LS) | LMMSE, practical prior | LMMSE, oracle prior | R3 (LS-fed) | Neural, LMMSE-fed |
|---|---|---|---|---|---|
| CDL-C, IRR 25 dB (in-distribution) | 20.49 (0.06) | 17.07 (0.02) | 16.94 (0.03) | 19.05 (0.06) | 18.81 (0.14) |
| CDL-C, IRR 20 dB | 20.54 (0.06) | 17.10 (0.02) | 16.96 (0.05) | not reached* | not reached* |
| CDL-C, IRR 35 dB | 20.46 (0.06) | 17.07 (0.02) | 16.93 (0.05) | 22.18 (0.05) | – |
| CDL-D | 18.62 (0.03) | not reached* | not reached* | 17.24 (0.00) | – |
| CDL-E | 18.62 (0.04) | not reached* | not reached* | 17.22 (0.01) | – |
| CDL-D, IRR 20 dB (joint) | 18.65 (0.03) | not reached* | – | not reached* | – |

(a) Three-seed mean with the cross-seed standard deviation in parentheses (seeds 42/43/44, 960 TTI × two Monte-Carlo runs per point).

(b) The oracle prior is the sample covariance of true channel realizations of CDL-C, the training channel, on every row; the practical prior is fitted once from IQ-imbalance-compensated LS pilot estimates over the training distribution (44,800 slots) and held fixed (Section III).

(c) The LMMSE arms and the LS chain run through different script paths and are not paired; the spread quoted for a comparison between them is the root-sum-square of the two arms' cross-seed standard deviations, a conservative cross-seed dispersion rather than a standard error.

(d) Neural, LMMSE-fed: the training configuration of R3" (Table VI) with the practical-prior LMMSE estimate replacing the LS estimate as its channel-estimate input; three training runs differing only in the training seed, each evaluated on seeds 42/43/44; the cell is the mean of the three runs' three-seed means with the SD across runs; evaluated on two conditions only (–). It is compared with R3" (Section VII-F), with which it is paired on evaluation seed, not with the R3 column; like the other LMMSE arms (note (c)), it is not paired with the practical-prior column, from which it differs by 1.75 dB in distribution.

(e) The oracle-prior diagnostic was not run on the joint condition.

*Does not reach 10% BLER at any swept SNR on any seed; minimum BLER over the evaluated range, at interior points of the sweep: practical prior 0.88–0.90 (CDL-D), 0.97 (CDL-E) and 0.88–0.90 (CDL-D, IRR 20 dB); oracle prior 0.87–0.88 (CDL-D) and 0.96–0.97 (CDL-E). For the LS-fed neural receiver see the notes of Table V. For the LMMSE-fed neural receiver at 20 dB IRR, 0.13–0.16 at the top of the sweep on every training run and seed.

### *G. Summary of Measured Results*

Three measured findings summarize Section VII. (1) Fair baseline: classical IQ-imbalance compensation clears the 256-QAM error floor entirely (L1 does not reach the 10% target at any swept SNR, with a minimum over the evaluated range of ≈0.82 at the top of the sweep → L2-real 20.49 dB), and the genuine neural gain over the properly-equipped baseline is 1.44 dB, in SIMO only and relative to the LS front end (Section VII-F); at rank-2 MIMO in the evaluated configuration, classical detection is near-optimal and the evaluated neural receiver does not match it. (2) Bounded receiver: the inference-time projection captures 63% of the unconstrained gain at $\Delta_{\max} = \ln 4$ and 99% at $\ln 16$, with exact classical fallback at $\Delta_{\max} = 0$ verified at floating-point precision. (3) Two-axis OOD: the bound is benign under channel shift and protective under impairment shift, where the unconstrained network fails catastrophically and bounded R5 outperforms both of its endpoints, and the same ordering holds when the impairment shift is combined with channel shift on the one joint condition evaluated. With deployment-grade optimization the neural path's GPU compute meets the 0.5 ms slot budget for the evaluated 51-PRB allocation on workstation-class accelerator hardware representative of AI-RAN inline acceleration, while full-carrier and UE-silicon inference remain open.

## VIII. Operator Perspective and Standardization

The decision framework for deploying AI/ML-native PHY in an operational network is not primarily about in-distribution BLER gain. It is about how the learned component interacts with the standardization timeline, the model-lifecycle management requirements of the RAN architecture, the per-TTI operational safety envelope, and the UE-side dependencies the operator does not control. This section situates R5 within those constraints.

### *A. Alignment with 3GPP TR 38.843*

3GPP TR 38.843 [28] established the Release-18 Study Item on AI/ML for the NR air interface with three primary use cases: CSI feedback, beam management, and positioning; the same direction is echoed in vendor 6G AI-native PHY programs [68], [69]. Release 19 specifies AI/ML-based beam management, positioning and CSI prediction [70]; two-sided CSI compression is carried in the Release 20 Phase 2 work item approved in June 2025 and still open [71], [72]; no data-channel neural receiver is within specified scope in any release. R5's architecture aligns with the TR 38.843 life-cycle management in four specific ways: (i) the residual-on-classical structure provides explicit separation of the learned block from the classical baseline, simplifying A/B testing and rollback; (ii) the rollback property ($\Delta_{\max} = 0 \Rightarrow \boldsymbol{L}_{\mathrm{R5}} = \boldsymbol{L}_{\mathrm{c}}$) is consistent with the performance-monitoring and fallback functionality of the TR 38.843 life-cycle management framework; (iii) the bounded $\Delta_{\max}$ gives the operator a quantifiable monitoring threshold, any LLR output deviation beyond $\Delta_{\max}$ from the R1 baseline is impossible by construction; BLER excursions remain empirical events to be monitored through receiver performance counters and field measurements; and (iv) the clip-saturation statistics of the bounded receiver – how often and how far the neural correction reaches the envelope $\pm\Delta_{\max}$, measured in Section VII – form a natural per-TTI model-monitoring signal that is directly compatible with the TR 38.843 data-collection framework.

### *B. O-RAN 7.2x Model Lifecycle*

Within the O-RAN 7.2x functional split [73], PHY functions are divided between the O-RAN distributed unit (O-DU, high-PHY) and the O-RAN radio unit (O-RU, low-PHY); the downlink receiver studied here executes at the UE, outside that split, while its uplink mirror would be a high-PHY function at the O-DU. The O-RAN AI/ML working group [65] specifies a model-lifecycle workflow spanning offline training, validation, controlled rollout, online inference, monitoring, and rollback. R5's design choices map one-to-one to this workflow: (i) training occurs offline in the service-management-and-orchestration (SMO) tier, (ii) validation is a distribution-shift evaluation analogous to the CDL-D/E protocol of Section V-B, (iii) rollout would follow the O-RAN model-distribution procedure [65] for a gNB-side instance and the UE vendor's update path for the UE-side instance studied here (Section VI-E), (iv) inference runs at the node serving the link, the UE for the downlink instance studied here, the gNB for an uplink deployment, with model packaging and update procedures aligned to the AI/ML lifecycle framework, (v) monitoring tracks clip saturation and BLER; the safety envelope bounds per-bit LLR deviation only; classical fallback is a configuration state, $\Delta_{\max} = 0$, and (vi) rollback is the tensor-level operation $\Delta_{\max} = 0$ which does not require a model swap.

### *C. Per-TTI Rollback and the Safety Envelope*

The bound of Theorem 1 is applied to every LLR of every TTI; it is not a mode that is entered. $\Delta_{\max}$ is a configuration parameter, and $\Delta_{\max} = 0$ is one of its values: the configuration at which the receiver's output is, bit for bit, the classical receiver's. Selecting that value is a configuration change, not a model swap, and takes effect on the next TTI processed under the new setting. Two things this paper does not provide, and does not claim: an online policy that selects $\Delta_{\max}$ from a monitored statistic, with its detection latency and false-alarm and missed-detection behavior, which is future work; the companion study [57] establishes a related impossibility result for bounded corrections concerning end-to-end recovery of a confidently wrong output and is therefore consistent with the per-bit deviation bound claimed here; and a validated timing behavior under a missed inference deadline. What is available by construction in the deadline case is the classical LLR vector, which the bounded receiver computes in its own path; whether a scheduler uses it in time is an implementation question outside this paper's evaluation. Stated plainly, the exact fallback at $\Delta_{\max} = 0$ is a structural property of the receiver, verified bit for bit; timely fallback under an unexpected failure has not been experimentally established, because no mechanism that detects an unreliable neural output and selects $\Delta_{\max} = 0$ is implemented or evaluated here. The identity is checked inside every evaluation sweep, with zero difference between the bounded output at $\Delta_{\max} = 0$ and the classical LLRs and between the bounded output at $\Delta_{\max} = \infty$ and the neural LLRs, in all 57 sweeps reported in Tables V and VI and on the 300 ns and joint conditions. The bound caps the per-bit deviation on every TTI at whatever setting is in force; it does not itself detect failure.

### *D. UE Power Class 1 and the 7 GHz Dependency Chain*

The cmWave deployment scenario assumed throughout this paper is predicated on UE Power Class 1 (PC1, 29 dBm) standardization at 7 GHz, which remains pending in 3GPP at the time of writing. If standardization slips to Power Class 2 (PC2, 26 dBm), the uplink coverage ratio and dense-urban cell radius degrade materially [9, Section VIII-G]. The R5 architecture of this paper is insensitive to the UE transmit power class, but the system-level capacity scaling on which the AI-native PHY business case rests is not. Operators planning AI-native cmWave rollout should track both the 3GPP TR 38.843 AI/ML timeline and the UE-side PC1 standardization, and sequence deployment accordingly. We note that the instance studied in this paper is a downlink receiver, which architecturally lives at the UE; for an uplink deployment the same construction lives at the operator-controlled gNB. The operator perspective in the present section is therefore on the AI/ML lifecycle and standardization framework, which applies in either case. UE-vendor adoption of an architecture with the rollback and bounded-deviation properties of R5 is what makes the operator-side performance-monitoring and fallback configuration tractable to reason about.

### *E. Operator Deployment Priorities*

Synthesizing the preceding considerations: the learned-PHY landscape today separates into three camps (see also [57], and the field-trial evidence of [74]): classical-only conservatism, which forgoes available gain; unconstrained end-to-end learning, which carries the silent-failure risk quantified in Section VII-C; and a small-and-targeted middle path that anchors learning to the classical chain. R5 sits squarely in the third camp, and the measured regime-dependence of the gain, conditional, not universal, corroborates that positioning: learning pays exactly where the classical chain is sub-optimal, and nowhere else. The recommended operator deployment sequence is then the following. First, certify the classical chain, including IQ-imbalance compensation (Section III-E), as the production baseline. Second, introduce R5 at $\Delta_{\max} = \ln 4$ through a UE-vendor-controlled implementation path, with rollback and clip-saturation monitoring exposed to operator performance counters. Third, validate gain on live traffic via controlled A/B testing, using the exact rollback as a bit-for-bit counterfactual to the classical receiver. Fourth, expand deployment as confidence in the monitoring pipeline grows, and revisit the bound as field statistics accumulate. At no stage does the operator commit to an unbounded neural receiver; the safety envelope is preserved throughout, and the remaining inference-latency question (Section VI-B) is a UE-silicon dependency rather than an operator-side risk.

### *F. Scope and Limitations of the Evaluation*

Four properties of the evaluation bound what the results establish; each is stated where it arises and collected here.

(1) Channel model. The channel is applied in the frequency domain as a per-subcarrier multiply with no cyclic prefix (Section II-D). This coincides with CP-OFDM at the evaluated delay spread and speed, but the model does not exercise inter-symbol interference from delay spread beyond the prefix, timing or carrier-frequency offset, or any coupling between OFDM symbols other than through the impairments; the 300 ns condition is reported as an in-model stability check for that reason. The results characterize the receivers under impairments whose inter-carrier interference is generated per symbol on a prefix-free sample stream; they do not establish behavior on a link where the excluded effects are present, and they would be expected to transfer to a time-domain CP-OFDM link only while the delay spread stays inside the prefix.

(2) DMRS grid. Pilots occupy every subcarrier of each DMRS symbol (Section II-B), twice the pilot density of the single-port type-1 allocation at the same data overhead. The LS front end shared by both receivers is stronger than it would be on the standard comb, and the neural receiver also consumes the pilot mask and the received grid directly; the relative gain under a comb-2 allocation was not measured and may differ.

(3) Classical estimator. All headline gains are relative to the LS classical chain. A classical chain with a practical-prior LMMSE estimator reaches 17.07 dB in distribution (Section VII-F), 2.0 dB ahead of the LS-fed unconstrained neural receiver; on the channel-shift conditions its fixed prior fails while the LS chain does not. Retrained on that front end, the neural receiver stays behind the practical-prior classical chain in distribution and does not reach the target at 20 dB IRR (Section VII-F); the headline gain remains a statement about the deployed LS chain.

(4) Fallback invocation. The exact fallback at $\Delta_{\max} = 0$ is a structural property, verified bit for bit, and the bound caps the per-bit deviation on every TTI; no mechanism that detects an unreliable neural output and selects $\Delta_{\max} = 0$ is implemented or evaluated, so timely fallback under an unexpected failure has not been demonstrated (Section VIII-C). The certificate is relative to the classical reference: a degraded classical chain degrades the bounded receiver with it (Section IV-B).

## IX. Conclusions and Future Work

This paper asked where a learned receiver actually helps at 7.125 GHz cmWave, measured the answer against a classical baseline that is given the IQ-imbalance compensation it is entitled to, and proposed a bounded-deviation receiver: an inference-time projection of a trained neural receiver onto a LLR-deviation envelope around the classical baseline, with bounded per-bit LLR deviation and exact rollback by construction (Theorem 1). The guarantee is a per-bit LLR-deviation certificate, not an end-to-end BLER guarantee; BLER behavior is measured. Under nominal conditions a fixed convex combination of the two receivers achieves lower BLER; under an unanticipated IRR shift the unconstrained receiver fails to reach the 10% BLER target at any swept SNR, the nominally-optimal mixture falls below the classical baseline at one shifted condition, while convex interpolation at a lower fixed weight attains a lower block error rate than the bounded receiver on every condition of the fusion comparison. What the bound contributes is of a different kind: a worst-case per-bit guarantee that holds by construction rather than by measurement and therefore extends to conditions not evaluated, and an exact fallback to the standardized receiver at $\Delta_{\max} = 0$ – an endpoint that convex interpolation also reaches at zero weight; what no alternative shares is the pre-specified per-bit cap at every nonzero setting. Prior work on worst-case LCMV beamforming [3] established that classical methods are near-optimal at the combiner stage, which leaves little room for a bounded learned correction there. The present paper sharpens that picture at the receive stage: the answer is conditional, not universal. Where the classical chain is genuinely sub-optimal, the SIMO configuration, in which LS estimation and Gray demapping leave headroom under residual impairments, a learned receiver delivers a real but modest gain. Where the classical chain is near-optimal, the evaluated rank-2 spatial-multiplexing setup with per-chain IQ-imbalance compensation, learning shows no measurable headroom in our experiments, mirroring the combiner-stage result.

Empirical findings are reported in Section VII. Classical IQ-imbalance compensation alone clears the 256-QAM error floor that an uncompensated receiver cannot cross, and the properly-equipped classical baseline (L2-real) reaches the 10% BLER operating point at 20.49 dB. Against this fair baseline the unconstrained R3 gains 1.44 dB in-distribution. Under impairment shift away from its training support, however, R3 fails silently and catastrophically, 10% BLER unreachable at IRR 20 dB, worse than the classical baseline at IRR 35 dB, which is precisely the deployment risk that has kept learned receivers out of standardized radios. The bounded R5 captures 63% of the unconstrained gain at $\Delta_{\max} = \ln 4$ and 99% at $\ln 16$ in-distribution, costs a few tenths of a decibel under benign channel shift, and under impairment shift outperforms both of its endpoints while never deviating more than $\Delta_{\max}$ from the classical LLRs. The deployment posture this supports is classical-anchored learning: the standardized receiver remains the production anchor, and the learned component is a bounded, auditable, exactly reversible correction around it. The exact fallback is a structural property; its timely invocation under an unexpected failure requires a detection policy that is not implemented here and remains future work (Section VIII-C). With deployment-grade optimization the neural path's GPU compute meets the 0.5 ms slot budget on workstation-class accelerator hardware representative of AI-RAN inline acceleration; real-time inference on UE silicon remains open; the exact classical fallback of Theorem 1 leaves the classical output available by construction; its use under a missed inference deadline is not evaluated here.

Five future-work directions are identified. (i) Extending the bounded-projection framework to other sub-optimal classical PHY blocks, interference cancellation, link adaptation, and cell-free MIMO [75], where the same classical-assumption-gap argument may apply. (ii) Evaluating R5 under the Rel-19 channel-model enhancements for 7–24 GHz [45] as they become available. (iii) A trained bounded residual distilled against the unconstrained network's LLRs, which may capture more of the gain at smaller $\Delta_{\max}$ than the inference-time projection. (iv) Extension to sub-THz deployment regimes (100–300 GHz), where classical-chain gaps are larger and a bounded correction is correspondingly more valuable. (v) A bandit-style online evaluation protocol that uses R5's exact rollback as a bit-for-bit counterfactual to the classical receiver in live operator networks, enabling statistically rigorous A/B testing of AI-native PHY under operator service-level agreements (SLAs).

## Acknowledgment

During the preparation of this work, the authors used generative AI tools (Claude, ChatGPT, Gemini) to assist with writing, code generation, and iterative simulation design. The authors reviewed and edited the content and take full responsibility for the accuracy and integrity of the final publication.

## References

[1] A. Elnashar, M. A. El-saidny, and M. R. Sherif, *Design, Deployment and Performance of 4G-LTE Networks: A Practical Approach*. Chichester, U.K.: Wiley, 2014, doi: 10.1002/9781118703434.

[2] A. Elnashar and M. A. El-saidny, *Practical Guide to LTE-A, VoLTE and IoT: Paving the Way Towards 5G*. Hoboken, NJ, USA: Wiley, 2018, doi: 10.1002/9781119063407.

[3] A. Elnashar, "Dual-space trust-region active-set optimization for robust LCMV beamforming with multiple worst-case constraints," Research Square, preprint, posted May 26, 2026, doi: 10.21203/rs.3.rs-9807253/v1.

[4] R. Baldemair et al., "Evolving wireless communications: Addressing the challenges and expectations of the future," IEEE Veh. Technol. Mag., vol. 8, no. 1, pp. 24–30, Mar. 2013, doi: 10.1109/MVT.2012.2234051.

[5] J. Andrews et al., "What will 5G be?" IEEE J. Sel. Areas Commun., vol. 32, no. 6, pp. 1065–1082, Jun. 2014, doi: 10.1109/JSAC.2014.2328098.

[6] E. Björnson, L. Sanguinetti, H. Wymeersch, J. Hoydis, and T. L. Marzetta, "Massive MIMO is a reality–What is next? Five promising research directions for antenna arrays," Digit. Signal Process., vol. 94, pp. 3–20, Nov. 2019, doi: 10.1016/j.dsp.2019.06.007.

[7] A. Bazzi, R. Bomfin, M. Mezzavilla, S. Rangan, T. S. Rappaport, and M. Chafii, "Upper mid-band spectrum for 6G: Vision, opportunity and challenges," IEEE Commun. Mag., vol. 64, no. 1, pp. 206–212, Jan. 2026, doi: 10.1109/MCOM.001.2500101.

[8] H. Miao, J. Zhang, P. Tang, L. Tian, X. Zhao, B. Guo, and G. Liu, "Sub-6 GHz to mmWave for 5G-Advanced and beyond," IEEE J. Sel. Areas Commun., vol. 41, no. 6, pp. 1945–1960, Jun. 2023, doi: 10.1109/JSAC.2023.3274175.

[9] A. Elnashar, S. Naser, E. Bahingayi, B. Alyas, S. Muhaidat, and M. Uysal, "Bridging mid-band and upper mid-band: A comprehensive coverage and capacity evaluation of 6G at 7 GHz cmWave versus 5G NR at 3.5 GHz," IEEE Open J. Commun. Soc., vol. 7, pp. 10404–10426, 2026, doi: 10.1109/OJCOMS.2026.3725774.

[10] T. O'Shea and J. Hoydis, "An introduction to deep learning for the physical layer," IEEE Trans. Cogn. Commun. Netw., vol. 3, no. 4, pp. 563–575, Dec. 2017, doi: 10.1109/TCCN.2017.2758370.

[11] S. Cammerer, F. Ait Aoudia, S. Dörner, M. Stark, J. Hoydis, and S. ten Brink, "Trainable communication systems: Concepts and prototype," *IEEE Trans. Commun.*, vol. 68, no. 9, pp. 5489–5503, Sep. 2020, doi: 10.1109/TCOMM.2020.3002915.

[12] M. Honkala, D. Korpi, and J. M. J. Huttunen, "DeepRx: Fully convolutional deep learning receiver," IEEE Trans. Wireless Commun., vol. 20, no. 6, pp. 3925–3940, Jun. 2021, doi: 10.1109/TWC.2021.3054520.

[13] Y. Ovadia, E. Fertig, J. Ren, Z. Nado, D. Sculley, S. Nowozin, J. V. Dillon, B. Lakshminarayanan, and J. Snoek, "Can you trust your model's uncertainty? Evaluating predictive uncertainty under dataset shift," in *Proc. Adv. Neural Inf. Process. Syst. (NeurIPS)*, vol. 32, 2019. arXiv:1906.02530.

[14] C. Guo, G. Pleiss, Y. Sun, and K. Q. Weinberger, "On calibration of modern neural networks," in Proc. 34th Int. Conf. Mach. Learn. (ICML), 2017, pp. 1321–1330.

[15] Y. Geifman and R. El-Yaniv, "Selective classification for deep neural networks," in Proc. Adv. Neural Inf. Process. Syst. (NeurIPS), 2017, pp. 4878–4887.

[16] C. Jiang, Z. Xu, and Y. Yan, "CARNet: Channel-adaptive receiver network for robust NextG communications," arXiv:2608.02172, 2026.

[17] M. Obeed and M. Jian, "Learning during detection: Continual learning for neural OFDM receivers via DMRS," arXiv:2602.20361, 2026.

[18] T. Zheng, C. Jiang, and L. Dai, "FM-Receiver: A foundation model enabled unified inner and outer neural receiver towards AI-native wireless communications," arXiv:2607.12555, 2026.

[19] L. Liu, L. Zheng, Y. Yi, and R. Calderbank, "A universal neural receiver that learns at the speed of wireless," arXiv:2602.15458, 2026.

[20] M. Tuononen, H. Penttinen, D. Vu, D. Korpi, V. Starck, and V. Hautamäki, "Out-of-distribution detection via channelwise feature aggregation in neural network-based receivers," arXiv:2505.15570, 2025.

[21] O. Simeone, S. Park, and M. Zecchin, "Conformal calibration: Ensuring the reliability of black-box AI in wireless systems," IEEE Commun. Mag., vol. 64, no. 8, pp. 179–187, Aug. 2026, doi: 10.1109/MCOM.001.2500247.

[22] F. Zhu et al., "Robust deep learning-based physical layer communications: Strategies and approaches," IEEE Network, vol. 40, no. 2, pp. 278–286, Mar. 2026, doi: 10.1109/MNET.2025.3567105.

[23] T. Le, T. Matsumura, Y. Ji, and J. C. S. Lui, "Formal verification for deep learning-based power control in massive MIMO," arXiv:2607.14500, 2026.

[24] O. Eger and N. Shlezinger, "Learning to refine LLRs: Modular neural augmentation for MIMO-OFDM receivers," in Proc. IEEE Int. Conf. Commun. (ICC), 2026, pp. 1–6, doi: 10.1109/ICC59461.2026.11587582.

[25] H. Ye, G. Y. Li, and B.-H. Juang, "Power of deep learning for channel estimation and signal detection in OFDM systems," IEEE Wireless Commun. Lett., vol. 7, no. 1, pp. 114–117, Feb. 2018, doi: 10.1109/LWC.2017.2757490.

[26] N. Shlezinger, J. Whang, Y. C. Eldar, and A. G. Dimakis, "Model-based deep learning," Proc. IEEE, vol. 111, no. 5, pp. 465–499, May 2023, doi: 10.1109/JPROC.2023.3247480.

[27] J. Hoydis et al., "Sionna: An open-source library for next-generation physical layer research," arXiv:2203.11854, 2022.

[28] 3GPP, "Study on artificial intelligence (AI)/machine learning (ML) for NR air interface," TR 38.843, V18.0.0, Dec. 2023.

[29] M. Biguesh and A. B. Gershman, "Training-based MIMO channel estimation: A study of estimator tradeoffs and optimal training signals," IEEE Trans. Signal Process., vol. 54, no. 3, pp. 884–893, Mar. 2006, doi: 10.1109/TSP.2005.863008.

[30] H. Huh, G. Caire, H. C. Papadopoulos, and S. A. Ramprashad, "Achieving massive MIMO spectral efficiency with a not-so-large number of antennas," IEEE Trans. Wireless Commun., vol. 11, no. 9, pp. 3226–3239, Sep. 2012, doi: 10.1109/TWC.2012.070912.111383.

[31] M. Soltani, V. Pourahmadi, A. Mirzaei, and H. Sheikhzadeh, "Deep learning-based channel estimation," IEEE Commun. Lett., vol. 23, no. 4, pp. 652–655, Apr. 2019, doi: 10.1109/LCOMM.2019.2898944.

[32] M. Alrabeiah and A. Alkhateeb, "Deep learning for TDD and FDD massive MIMO: Mapping channels in space and frequency," in Proc. 53rd Asilomar Conf. Signals, Syst., Comput., 2019, pp. 1465–1470, doi: 10.1109/IEEECONF44664.2019.9048929.

[33] Y. Yang, F. Gao, X. Ma, and S. Zhang, "Deep learning-based channel estimation for doubly selective fading channels," IEEE Access, vol. 7, pp. 36579–36589, 2019, doi: 10.1109/ACCESS.2019.2901066.

[34] Y. Liao, Y. Hua, and Y. Cai, "Deep learning based channel estimation algorithm for fast time-varying MIMO-OFDM systems," IEEE Commun. Lett., vol. 24, no. 3, pp. 572–576, Mar. 2020, doi: 10.1109/LCOMM.2019.2960242.

[35] J. G. Proakis and M. Salehi, *Digital Communications*, 5th ed. New York, NY, USA: McGraw-Hill, 2008.

[36] A. Mohammadian and C. Tellambura, "RF impairments in wireless transceivers: Phase noise, CFO, and IQ imbalance – A survey," *IEEE Access*, vol. 9, pp. 111718–111791, 2021, doi: 10.1109/ACCESS.2021.3101845.

[37] 3GPP, "NR; Physical channels and modulation," TS 38.211, V17.5.0, Jul. 2023.

[38] S. Ahmadi, 5G NR: Architecture, Technology, Implementation, and Operation of 3GPP New Radio Standards. London, U.K.: Academic Press, 2019.

[39] E. Dahlman, S. Parkvall, and J. Sköld, 5G NR: The Next Generation Wireless Access Technology, 2nd ed. London, U.K.: Academic Press, 2020.

[40] S. Lee, J. Yoon, G. Xu, S. Park, J. Kim, H. Choi, J. Noh, and S. Jung, "Pioneering 6G spectrum exploration: Outdoor field test for extreme-MIMO in the 7 GHz band," Samsung Research Blog, Mar. 2026. [Online]. Available: https://research.samsung.com/blog/Pioneering-6G-Spectrum-Exploration-Outdoor-Field-Test-for-Extreme-MIMO-in-the-7-GHz-Band. Accessed: Sep. 5, 2026.

[41] 3GPP, "NR; Physical layer procedures for data," TS 38.214, V17.5.0, 2023.

[42] 3GPP, "NR; Multiplexing and channel coding," TS 38.212, V17.5.0, Apr. 2023.

[43] 3GPP, "Study on channel model for frequencies from 0.5 to 100 GHz," TR 38.901, V17.0.0, Mar. 2022.

[44] P. Kyösti, J. Meinilä, L. Hentilä, X. Zhao, T. Jämsä, C. Schneider, et al., "WINNER II channel models," IST-4-027756 WINNER II, Deliverable D1.1.2, v1.2, Feb. 2008.

[45] Nokia, Nokia Shanghai Bell, "Study on channel modelling enhancements for 7–24 GHz for NR," Doc. RP-234018, 3GPP TSG RAN #102, Dec. 2023.

[46] D. Shakya, M. Ying, T. S. Rappaport, H. Poddar, P. Ma, Y. Wang, and I. Al-Wazani, "Comprehensive FR1(C) and FR3 lower and upper mid-band propagation and material penetration loss measurements and channel models in indoor environment for 5G and 6G," IEEE Open J. Commun. Soc., vol. 5, pp. 5192–5218, 2024, doi: 10.1109/OJCOMS.2024.3431686.

[47] D. Shakya et al., "Propagation measurements and channel models in indoor environment at 6.75 GHz FR1(C) and 16.95 GHz FR3 upper mid-band spectrum for 5G and 6G," in Proc. IEEE Global Commun. Conf. (GLOBECOM), 2024, pp. 998–1003, doi: 10.1109/GLOBECOM52923.2024.10901735.

[48] D. Shakya et al., "Urban outdoor propagation measurements and channel models at 6.75 GHz FR1(C) and 16.95 GHz FR3 upper mid-band spectrum for 5G and 6G," in Proc. IEEE Int. Conf. Commun. (ICC), 2025, pp. 3291–3296, doi: 10.1109/ICC52391.2025.11161884.

[49] D. Shakya et al., "Angular spread statistics for 6.75 GHz FR1(C) and 16.95 GHz FR3 mid-band frequencies in an indoor hotspot environment," in Proc. IEEE Wireless Commun. Netw. Conf. (WCNC), 2025, pp. 1–6, doi: 10.1109/WCNC61545.2025.10978475.

[50] M. Ying et al., "Upper mid-band channel measurements and characterization at 6.75 GHz FR1(C) and 16.95 GHz FR3 in an indoor factory scenario," in Proc. IEEE Int. Conf. Commun. (ICC), 2025, pp. 3303–3308, doi: 10.1109/ICC52391.2025.11160744.

[51] 3GPP, "Study on new radio access technology: Radio Frequency (RF) and co-existence aspects," TR 38.803, V14.3.0, Apr. 2022.

[52] P. Glasserman and D. D. Yao, "Some guidelines and guarantees for common random numbers," *Management Science*, vol. 38, no. 6, pp. 884–908, Jun. 1992, doi: 10.1287/mnsc.38.6.884.

[53] J.-J. van de Beek, O. Edfors, M. Sandell, S. K. Wilson, and P. O. Börjesson, "On channel estimation in OFDM systems," in Proc. IEEE 45th Veh. Technol. Conf. (VTC), Chicago, IL, USA, Jul. 1995, vol. 2, pp. 815–819, doi: 10.1109/VETEC.1995.504981.

[54] F. Tosato and P. Bisaglia, "Simplified soft-output demapper for binary interleaved COFDM with application to HIPERLAN/2," in Proc. IEEE Int. Conf. Commun. (ICC), 2002, doi: 10.1109/ICC.2002.996940.

[55] A. Caciularu and D. Burshtein, "Blind channel equalization using variational autoencoders," in Proc. IEEE Int. Conf. Commun. Wkshps (ICC Wkshps), 2018, doi: 10.1109/ICCW.2018.8403666.

[56] M. Goutay, F. A. Aoudia, J. Hoydis, and J.-M. Gorce, "Machine learning for MU-MIMO receive processing in OFDM systems," IEEE J. Sel. Areas Commun., vol. 39, no. 8, pp. 2318–2332, Aug. 2021, doi: 10.1109/JSAC.2021.3087224.

[57] A. Elnashar, "When does a neural receiver help? Calibration-drift benchmarking and detect-and-rollback for 5G/6G NR," arXiv:2605.26157, 2026.

[58] D. P. Kingma and J. Ba, "Adam: A method for stochastic optimization," in *Proc. 3rd Int. Conf. Learn. Represent. (ICLR)*, San Diego, CA, USA, May 2015. arXiv:1412.6980.

[59] I. Loshchilov and F. Hutter, "Decoupled weight decay regularization," in *Proc. 7th Int. Conf. Learn. Represent. (ICLR)*, New Orleans, LA, USA, May 2019. arXiv:1711.05101.

[60] I. Loshchilov and F. Hutter, "SGDR: Stochastic gradient descent with warm restarts," in *Proc. 5th Int. Conf. Learn. Represent. (ICLR)*, Toulon, France, Apr. 2017. arXiv:1608.03983.

[61] P. Micikevicius, S. Narang, J. Alben, G. Diamos, E. Elsen, D. Garcia, B. Ginsburg, M. Houston, O. Kuchaiev, G. Venkatesh, and H. Wu, "Mixed precision training," in *Proc. 6th Int. Conf. Learn. Represent. (ICLR)*, Vancouver, BC, Canada, Apr.–May 2018. arXiv:1710.03740.

[62] NVIDIA Corporation, "NVIDIA TensorRT," NVIDIA Developer Documentation. [Online]. Available: https://developer.nvidia.com/tensorrt. Accessed: Jun. 27, 2026.

[63] NVIDIA Corporation, "NVIDIA Aerial CUDA-Accelerated RAN," NVIDIA Developer Documentation. [Online]. Available: https://developer.nvidia.com/aerial-cuda-accelerated-ran. Accessed: Jun. 27, 2026.

[64] Nokia Bell Labs, "Toward a 6G AI-native air interface," White Paper, 2021. [Online]. Available: https://onestore.nokia.com/asset/210299. Accessed: Sep. 5, 2026.

[65] O-RAN Alliance, "AI/ML workflow framework," O-RAN.WG2.AIML-v01.03, 2023.

[66] M. Honkala, D. Korpi, E. Raninen, and J. M. J. Huttunen, "EqDeepRx: Learning a scalable and interference mitigating MIMO receiver," arXiv:2602.11834, 2026.

[67] M. Obeed and M. Jian, "Hybrid neural/traditional OFDM receiver with learnable decider," in Proc. IEEE 36th Int. Symp. Pers., Indoor Mobile Radio Commun. (PIMRC), 2025, pp. 1–6, doi: 10.1109/PIMRC62392.2025.11275438.

[68] Huawei Technologies, "6G: The Next Horizon – From Connected People and Things to Connected Intelligence," White Paper, 2022. [Online]. Available: https://www.huawei.com/en/huaweitech/future-technologies/6g-white-paper. Accessed: Sep. 5, 2026.

[69] Qualcomm Technologies, Inc., "Empowering next-generation user experiences and services at scale with 6G," Sep. 2025. [Online]. Available: https://www.qualcomm.com/news/onq/2025/09/empowering-ai-user-experiences-with-6g. Accessed: Sep. 5, 2026.

[70] 3GPP, "New WID on artificial intelligence (AI)/machine learning (ML) for NR air interface," RP-234039, TSG RAN#102, Dec. 2023.

[71] 3GPP, "Artificial intelligence (AI)/machine learning (ML) for NR air interface Phase 2," Work Item NR_AIML_air_Ph2 (Work Item 1080085, latest WID RP-260511), approved TSG RAN#108, Jun. 2025.

[72] X. Lin, "A tale of two mobile generations: 5G-Advanced and 6G in 3GPP Release 20," IEEE Commun. Standards Mag., early access, 2025, doi: 10.1109/MCOMSTD.2025.3613219.

[73] O-RAN Alliance, "O-RAN architecture description," O-RAN.WG1.OAD-R003-v09.00, 2023.

[74] R. Luostari, D. Korpi, M. Honkala, and J. M. J. Huttunen, "Adapting to reality: Over-the-air validation of AI-based receivers trained with simulated channels," in Proc. IEEE Wireless Commun. Netw. Conf. (WCNC), 2025, pp. 1–6, doi: 10.1109/WCNC61545.2025.10978254.

[75] H. Q. Ngo, A. Ashikhmin, H. Yang, E. G. Larsson, and T. L. Marzetta, "Cell-free massive MIMO versus small cells," IEEE Trans. Wireless Commun., vol. 16, no. 3, pp. 1834–1850, Mar. 2017, doi: 10.1109/TWC.2017.2655515.

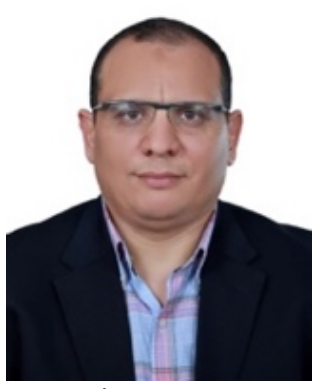

**A**YMAN ELNASHAR Dr. Ayman Elnashar is Vice President of Technology Strategy, Architecture & Innovation at etisalat UAE and Adjunct Professor at Khalifa University’s Department of Computer and Information Engineering. He holds a PhD in Electrical Communications Engineering and an Executive MBA.

With 30 years of combined academic and industry experience, Dr. Elnashar leads integrated strategy and innovation across mobile and fixed networks, IT applications, multi-cloud and AI at etisalat UAE. He has spearheaded national and regional programs including the region’s first 3G, 4G and 5G launches, telco and IT cloud modernization, AI-first transformation, sovereign AI cloud initiatives and large-scale automation. He previously held senior leadership roles at du (UAE), Mobily (KSA) and Orange (Egypt), and chaired the GCC Open RAN Alliance and the UAE 5G Committee.

Throughout his career, he has worked to bridge industry and academia. He established the UAE 5G Innovation Gate (U5GIG), a national platform connecting six UAE universities, global technology vendors and enterprises to accelerate joint innovation. He serves on the Industry Advisory Boards of NYU Abu Dhabi, Canadian University Dubai, RIT Dubai and the American University of Sharjah, and is a frequent keynote speaker and mentor.

On the scholarly front, Dr. Elnashar has authored three Wiley reference books and an extensive body of peer-reviewed publications and industry whitepapers. His research spans wireless networks, AI/ML, AI-native networks, cloud-native systems, smart cities and IoT, with a focus on translating advanced technology into practical, deployable solutions.

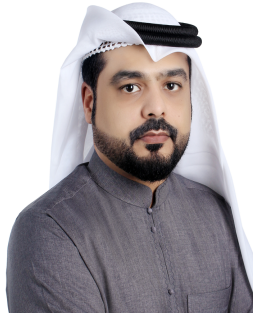

**MOHAMMED ALHAJ** received his M.Sc. degree in Artificial Intelligence with Distinction from the University of Bath, United Kingdom, and his B.Sc. degree in Telecommunications Engineering with honours from Yarmouk University, Jordan. He has more than 16 years of experience across telecommunications engineering, IT systems, process governance, digital transformation, and technology strategy.

He is currently leading technology innovation initiatives at e& UAE, where he supports the development of long-term AI, autonomous networks, and 6G innovation programs. He is also a Visiting Researcher at Khalifa University, contributing to applied research at the intersection of artificial intelligence, wireless networks, and future communication systems. His work focuses on translating advanced research into practical, scalable solutions for telecom networks, intelligent operations, and data-driven enterprise transformation, while connecting industry, academia, regulators, and global technology partners to accelerate national-scale pilots and emerging technology validation.

His research interests include AI for telecommunications, AI-native and autonomous networks, multimodal learning for network understanding, and the intersection of language, topology, protocol, radio, optical, and operational data modalities for intelligent network analysis and decision-making.